\documentclass[11pt,letterpaper]{article}
\usepackage[utf8]{inputenc}
\usepackage[T1]{fontenc}
\usepackage[english]{babel}
\usepackage[letterpaper]{geometry}
\usepackage{setspace}
\usepackage{indentfirst}
\usepackage{algorithm}
\usepackage{algpseudocode}
\usepackage{float}
\usepackage{amsmath, amsfonts, amssymb, amsthm, mathtools, actuarialsymbol}
\theoremstyle{plain}
\newtheorem{theorem}{Theorem}[section]

\theoremstyle{definition}
\newtheorem{definition}[theorem]{Definition}
\newtheorem{assumption}[theorem]{Assumption}
\newtheorem{remark}[theorem]{Remark}
\newtheorem{lemma}[theorem]{Lemma}
\newtheorem{corollary}[theorem]{Corollary}
\numberwithin{equation}{section}
\newtheorem{proposition}[theorem]{Proposition}
\usepackage{upgreek}
\usepackage{amsmath}

\usepackage{tikz}
\usetikzlibrary{positioning}
\usepackage{graphicx}
\usepackage{booktabs}
\usepackage{caption}
\usepackage{subcaption}
\usepackage{longtable}
\usepackage{tikz}
\usetikzlibrary{arrows.meta, positioning, shapes.geometric}
\usetikzlibrary{positioning, arrows.meta}
\usepackage{authblk}
\usepackage{fancyhdr}
\usepackage[authoryear]{natbib}
\usepackage{hyperref}
\usepackage[capitalise]{cleveref}
\hypersetup{
    colorlinks=true,
    allcolors=blue,
    linktoc=all,
    pdfborder={0 0 0},
}

\title{Optimal Retirement and Annuitization via Stochastic Vitality}

\author[1]{Criscent Birungi}
\author[1]{Cody Hyndman\thanks{Corresponding author. Emails:
     \href{mailto:criscent.birungi@concordia.ca}{criscent.birungi@concordia.ca},
     \href{mailto:cody.hyndman@concordia.ca}{cody.hyndman@concordia.ca}}}

\affil[1]{Department of Mathematics and Statistics, Concordia University, Montr\'eal, QC, Canada}

\date{December 30, 2026}

\begin{document}
\maketitle

\begin{abstract}
\noindent
Traditional lifecycle models commonly rely on age-based mortality laws, which do not fully capture uncertainty in individual health dynamics. This paper develops a vitality-based mortality framework in which death occurs when a latent health reserve is depleted, so that mortality risk evolves stochastically over the life cycle. The agent optimally chooses consumption, labor supply, portfolio allocation, and the timing of irreversible annuitization under joint financial and mortality risk, with utility defined over habit-adjusted consumption and leisure. We formulate the joint control and stopping problem as a two-dimensional variational inequality. Freezing the flow term in the reduced Hamilton-Jacobi-Bellman equation yields a closed-form continuation proxy and explicit consumption, labor and portfolio rules. On the interior working branch, higher vitality volatility raises consumption and lowers labor at given wealth and vitality, with the largest consumption effect at low vitality. The separable wealth dependence yields the Merton share. The annuity payout and the feasibility of purchase vary with vitality, and the location of an optimal stopping boundary remains undetermined. Our illustrations impose a feasible annuitization threshold. A feasible strategy financed by labor income gives an independent lower bound on the wealth required for immediate annuitization to be optimal. From a societal perspective, the vitality-based framework provides a quantitative basis for studying retirement decisions under heterogeneous, personalized longevity risk, and for connecting health uncertainty to annuity demand, late-life labor supply, and the design of retirement systems in aging populations.

\vspace{1em}

\vspace{1em}

\end{abstract}

\section{Introduction}\label{sec:intro_vitality}
\noindent The decision to annuitize accumulated wealth into a lifelong income stream is a central retirement choice, trading investment flexibility for longevity insurance~\citep{buttarazzi2025optimal, davidoff2005annuities, inkmann2011deep}. This decision is increasingly complex due to rising life expectancy and the growing prevalence of flexible late‑career labor income~\citep{chai2009extending, lorenz2021money, fan2024estimation}, both of which materially affect the timing and value of annuitization.  Building on classical work on consumption and portfolio choice
\citep{merton1975optimum,karatzas1998methods}, \citet{birungi2026habit}
study annuitization with habit formation, flexible labor supply, and
deterministic Gompertz mortality. For a benchmark that freezes the hazard
at the attained age, they derive a Hamilton-Jacobi-Bellman variational
inequality and give sufficient conditions for optimality. They report
trial thresholds and lower bounds for the optimal threshold. A common
age-dependent hazard does not capture individual health shocks.  \citet{zhu2025mortality} model heterogeneity in individual
health trajectories through stochastic vitality and
illustrate its implications for annuity pricing and
consumption decisions.

We adopt a vitality-based mortality framework in which the remaining lifetime is the first-passage time of a latent health reserve.  The idea of representing biological aging through a declining stochastic vitality process originates in biodemography, beginning with the seminal work of \citet{strehler1960general} and subsequently developed through stochastic vitality models using Brownian motion and related diffusions~\citep{anderson1992vitality, anderson2000vitality, aalen2004survival, li2009vitality, skiadas2009comparing}.  In the continuous first-passage model we adopt, death occurs when vitality first reaches zero. Individuals with the same initial vitality can have different lifetimes because their health evolves stochastically.  %
Building on earlier work, recent actuarial studies have revisited this problem. For example, \citet{shimizu2021does} propose the Survival Energy Model (SEM), while \citet{shimizu2023survival} extend the approach using inverse-Gaussian dynamics and explicit mortality functions. More recently, \citet{mitsuda2024mortality} developed a functional-data version of the model, allowing for more flexible non-parametric estimation. These contributions demonstrate that vitality‑based first‑passage models offer both biological interpretability and empirical tractability for modern mortality applications.

 The economic contribution of this paper is to incorporate stochastic vitality dynamics into the habit-formation life-cycle model of \citet{birungi2026habit}. Freezing the flow term in the reduced Hamilton-Jacobi-Bellman equation yields a closed-form continuation proxy, from which we derive explicit consumption, labor, and portfolio rules. In the full model, we also give a lower bound on the wealth required for immediate annuitization to be optimal. Utility is defined over habit-adjusted consumption and leisure, and we adopt a constant wage, a constant risk-free rate, and no bequest motive, to isolate the role of health volatility. The literature on optimal consumption, labor, and portfolio choice under habit formation~\citep{constantinides1990habit, sundaresan1989intertemporally, detemple1991asset, dybvig1995dusenberry} provides the foundation for our analysis, while the actuarial annuitization literature~\citep{milevsky1998optimal, davidoff2005annuities, horneff2008following} offers a benchmark for our results on retirement timing and annuity demand.

Our findings on the wealth-vitality $(y,v)$ state space are as follows. On the interior working branch, higher vitality volatility raises consumption and leisure and lowers labor supply at given wealth and vitality, with the largest consumption effect at low vitality. These directions follow from the frozen-$\chi$ formula, in which a higher volatility lowers the risk-adjusted value of the remaining lifetime. Under the separable benchmark the risky-asset share coincides with the classical Merton fraction and is independent of the habit and vitality parameters, so that vitality volatility affects the intertemporal allocation of consumption and labor rather than financial risk-taking. The annuity payout rate $k(v)$ and the feasibility of purchase vary with vitality. 

At any crossing of the frozen multiplier and the annuity obstacle, smooth fit fails (Lemma~\ref{lem:no_smooth_fit_frozen}). 
This does not exclude smooth fit at a free boundary of the obstacle problem, and the location of the optimal stopping boundary remains undetermined. The numerical illustrations therefore impose a feasible annuitization threshold. In the full model, a strategy that finances consumption from labor income gives a lower bound on the wealth required for immediate annuitization to be optimal (Proposition~\ref{prop:lower_bound_annuitization}); at the calibration this bound lies well above the imposed threshold.

The remainder of the paper is structured as follows. Section~\ref{market_model_vitality} presents the economic environment, the vitality dynamics, and the optimization problem. Section~\ref{Numerical_Implementation_vitality} presents numerical illustrations and discusses the economic implications. Section~\ref{Conclusion_Recommendations_vitality} presents conclusions and recommendations for future research.

\section{Economic background}\label{market_model_vitality}
\noindent
This section describes the financial market, the habit-formation mechanism, the labor-leisure trade-off, the vitality-based mortality model, and the assumptions that isolate the role of health uncertainty.

\subsection{Financial market and wealth dynamics}
\noindent
On a filtered probability space
$(\Omega,\mathcal{F},\{\mathcal{F}_t\}_{t\ge0},\mathbb{P})$ satisfying the usual conditions, the agent trades continuously in a risk-free money-market account and a risky stock, with prices
\begin{align}
dS_t^0 &= r S_t^0\,dt, \qquad S_0^0 = 1,\\
dS_t^1 &= \mu S_t^1\,dt + \sigma S_t^1\,dW_t^S, \qquad S_0^1>0,
\end{align}
for constants $r>0$, $\mu\in\mathbb{R}$, $\sigma>0$ and a standard Brownian motion $W^S$. Holding $\phi_t^0$ units of the risk-free asset and $\phi_t^1$ units of the stock, wealth is
\begin{equation}
X_t = \phi_t^0 S_t^0 + \phi_t^1 S_t^1 .
\label{total_wealth_labour}
\end{equation}
Consumption $c_t\ge0$ and labor supply $b_t\ge0$ are chosen continuously. Labor income is earned at a constant base rate $w>0$ scaled by the habit stock, giving an effective wage $wZ_t$ per unit of labor. With $\pi_t:=\phi_t^1S_t^1$ the dollar amount in the risky asset, the
self-financing condition gives
\begin{equation}
dX_t = \bigl[\, rX_t + \pi_t(\mu-r) - c_t + w Z_t b_t \,\bigr]dt
       + \sigma\pi_t\,dW_t^S .
\label{wealth_sde_labour}
\end{equation}

\begin{assumption}[Constant wage per unit of habit]\label{ass:constant_wage_vit}
The wage $w$ per unit of habit stock is constant, so labor income is $wZ_tb_t$.
\end{assumption}

\begin{assumption}[Constant risk-free rate]\label{ass:constant_r_vit}
The risk-free rate $r>0$ is constant.
\end{assumption}

\begin{assumption}[No bequest motive]\label{ass:no_bequest_vit}
The agent has no bequest motive; wealth is either consumed or annuitized.
\end{assumption}

\subsection{Habit formation and normalized state variables}
\noindent
The agent derives utility from consumption relative to an internal habit
stock $Z_t$. Following \cite{angoshtari2022optimal},
\begin{equation}
dZ_t = \tilde{\rho}\,(c_t - Z_t)\,dt, \qquad Z_0 = z>0,
\label{enq:Habit_model}
\end{equation}
with $\tilde{\rho}>0$ the speed of adjustment. Consumption cannot fall
below a fixed fraction of the current habit,
\begin{equation}
c_t \ge \alpha Z_t , \qquad \alpha\in(0,1],
\label{eq:consumption_floor}
\end{equation}
where $\alpha$ measures the strength of the addictiveness constraint: $\alpha\to0$ removes the constraint, while at $\alpha=1$ consumption cannot fall below the habit stock, so the habit stock is nondecreasing. Consumption may still fall while staying above the stock. The floor is proportional to $Z_t$ because it represents a minimum consumption level relative to the current standard of living, rather than a fixed subsistence level. This proportional specification also preserves homogeneity, whereas an absolute floor $c_t\ge\bar c$ would introduce $Z_t$ as an additional state variable.

\begin{lemma}[Scale reduction]\label{lem:Dimensionality_Reduction}
Define the single state $y_t := X_t/Z_t$ and the normalized controls $p_t := \pi_t/X_t$, $\kappa_t := c_t/Z_t$. Applying It\^o's lemma to $y_t$ and using \eqref{wealth_sde_labour}-\eqref{enq:Habit_model},
\begin{equation}\label{eq:y_dynamics_clean}
\mathrm{d}y_t
=
\Bigl[(r+\tilde{\rho})y_t + p_t y_t (\mu-r)
      - \kappa_t (1+\tilde{\rho} y_t)
      + w\,b_t\Bigr]\mathrm{d}t
+ \sigma p_t y_t\,\mathrm{d}W_t^S,
\end{equation}
while the habit satisfies $\mathrm{d}Z_t = \tilde{\rho}Z_t(\kappa_t - 1)\,\mathrm{d}t$.
\end{lemma}

\noindent Setting $\kappa_t=\alpha$ and $p_t=0$ in \eqref{eq:y_dynamics_clean}
removes the diffusion term and leaves the deterministic dynamics
\begin{equation}\label{eq:min_plan_dynamics}
  dy_t = \bigl[(r+\tilde{\rho}(1-\alpha))\,y_t-\alpha+wb_t\bigr]dt ,
\end{equation}
so the minimal consumption plan is sustainable precisely on
\begin{equation}\label{eq:solvency_floor}
  y_t \;\ge\; \underline y:=\max\left\{0,\
  \frac{\alpha-w\bar b}{r+\tilde{\rho}(1-\alpha)}\right\}.
\end{equation}
When $w\bar b<\alpha$, $\underline y>0$ is an unstable steady state of \eqref{eq:min_plan_dynamics} at maximal labor: below $\underline y$ the ratio reaches zero in finite time while \eqref{eq:consumption_floor} still binds. When $w\bar b>\alpha$, $\underline y=0$, and zero is a state constraint with inward drift $w\bar b-\alpha>0$ at maximal labor. It is not a steady state of that policy.

\begin{definition}[Utility function]\label{sec:utility_function}
Following \citet{birungi2026habit}, we combine the
consumption-to-habit ratio of
\citet{angoshtari2022optimal} with leisure to form
the composite good $\kappa_t(1-b_t)^\psi$.
Utility is given by
\begin{equation}\label{eqn:utility_fun_2:vitality}
U(\kappa_t,b_t)
=
\frac{1}{1-\gamma}
\left(\kappa_t (1 - b_t)^{\psi}\right)^{1-\gamma},
\end{equation}
with CRRA coefficient $\gamma>0$, $\gamma\neq1$, and leisure preference weight $\psi>0$.
\end{definition}
\begin{assumption}[Parameter restrictions]\label{ass:parameters_vit}
Throughout, $\bar b<1$, and
\begin{equation}\label{eq:param_restrictions}
  \Lambda:=\beta-(1-\gamma)\Bigl(r+\frac{(\mu-r)^{2}}{2\gamma\sigma^{2}}\Bigr)>0,
  \qquad
  \psi(1-\gamma)-\gamma<0 .
\end{equation}
The first is the transversality condition for the infinite-horizon problem; the second makes leisure a normal good and ensures the exponent in \eqref{eq:b_star_deterministic} is well defined. The full optimization problem \eqref{eq:objective_vitality_clean} is restricted to $\gamma>1$ and $w\bar b\ge\alpha$.
\end{assumption}

\begin{definition}[Admissible strategy from $(t,y,v)$]\label{admissible:vitality}
Let $(t,y,v)\in[0,\infty)\times\mathbb{R}_+\times\mathbb{R}_+$.
Progressively measurable processes $(p_s,\kappa_s,b_s)_{s\ge t}$ together with an $\mathcal{F}_s$-stopping time $\tau_a$ with values in $[t,\infty]$ form an admissible strategy from $(t,y,v)$ if, with $\tau:=\tau_a\wedge\tau_d$,
\begin{itemize}
  \item[(i)] $\displaystyle\int_t^{T\wedge\tau}\bigl(|p_s|^2+\kappa_s+b_s\bigr)ds<\infty$
        a.s.\ for every $T>t$;
  \item[(ii)] $\kappa_s\ge\alpha$ a.s.\ for all $s\in[t,\tau)$;
  \item[(iii)] $b_s\in[0,\bar b]$ a.s.\ for all $s\in[t,\tau)$;
  \item[(iv)] the associated ratio process satisfies
        $y_s^{p,\kappa,b}\ge0$ for all $s\in[t,\tau]$, and at $y_s=0$ the risky holding is specified through $p_sy_s=0$;
  \item[(v)] on $\{\tau_a<\tau_d\}$,
        \begin{equation}\label{eq:admissible_purchase}
          y_{\tau_a}\ge\alpha\,\ddot a_r(V_{\tau_a})\quad\text{a.s.}
        \end{equation}
\end{itemize}
On $\{\tau_d\le\tau_a\}$ the terminal payoff is zero. We write the set of admissible strategies as $\mathcal{A}(t,y,v)$, since the initial vitality level $v$ affects both the death time $\tau_d$ and annuitization constraints. In the full model we assume $w\bar b\ge\alpha$, so that the minimum consumption rate can be financed by labor income even at zero wealth.
\end{definition}

\subsection{The vitality mortality framework}\label{sec:vitality_dynamics}
\noindent
Mortality arises from the stochastic depletion of a latent health reserve. Following \citet{zhu2025mortality} and the biodemographic foundations of \citet{strehler1960general, anderson2000vitality}, the vitality process $V_t$ lives on the same probability space as the
financial market and death occurs at
\begin{equation}\label{eq:vitality_first_reaches_zero}
\tau_d=\inf\{t\ge0: V_t\le0\}.
\end{equation}
Vitality decomposes as
\begin{equation}\label{eq:vitality_fundamental_clean}
V_t = V_0 - A_t - B_t - J_t, \qquad t\ge0,
\end{equation}
where $V_0>0$ is baseline health, $A_t$ captures deterministic aging with $\mathrm{d}A_t=\delta\,\mathrm{d}t$ at the constant rate $\delta>0$, $B_t$ captures stochastic health fluctuations with $\mathrm{d}B_t=\sigma_V\,\mathrm{d}W_t^V$, and $J_t$ would carry sudden health shocks, set to zero in this continuous baseline. Hence
\begin{equation}\label{eq:vitality_SDE}
\mathrm{d}V_t = -\delta\,\mathrm{d}t - \sigma_V\,\mathrm{d}W_t^V,
\qquad V_0>0 .
\end{equation}
The Brownian motions $W^S$ and $W^V$ are independent, and vitality is observable to both the agent and the insurer.\footnote{Observability allows the annuity payout rate $k(v)$ to be contracted on the vitality level at retirement, rewarding agents with lower vitality, and thus shorter expected remaining lifetimes, with higher payments, consistent with actuarial fairness.} This yields a first-passage mortality model in which idiosyncratic health uncertainty drives survival, with no direct wealth-mortality channel; since the drift is negative and the diffusion non-degenerate, $\tau_d<\infty$ almost surely. For $\gamma>1$, the objective below is finite. Before purchase, $\kappa(1-b)^{\psi}\ge\alpha(1-\bar b)^{\psi}>0$, so running utility is bounded. At purchase, \eqref{eq:admissible_purchase} gives $\kappa=y_{\tau_a}/\ddot a_r(V_{\tau_a})\ge\alpha$, and $\ddot a_\beta(v)\le1/\beta$, so the purchase payoff is also bounded. Discounting and the admissible strategy in Proposition~\ref{prop:lower_bound_annuitization} then give a finite value. The joint state is
\begin{align}
\mathrm{d}y_t &= \Bigl[(r+\tilde{\rho})y_t + p_t y_t(\mu-r)
   - \kappa_t(1+\tilde{\rho}y_t) + w b_t\Bigr]\mathrm{d}t
   + \sigma p_t y_t\,\mathrm{d}W_t^S, \label{eq:y_SDE_vitality}\\
\mathrm{d}V_t &= -\delta\,\mathrm{d}t - \sigma_V\,\mathrm{d}W_t^V,
   \label{eq:v_SDE_vitality}
\end{align}
and \eqref{eq:y_SDE_vitality}-\eqref{eq:v_SDE_vitality} form a time-homogeneous controlled Markov model in the state $(y,v)$. Neither the dynamics nor the payoff depend on calendar time, so the value function depends only on $(y,v)$. 
The Gompertz benchmarks in \citet{birungi2025optimal,birungi2026habit} freeze the hazard at the attained age. Here no such approximation is needed, and the annuitization decision depends on wealth relative to habit and on current vitality.

\begin{assumption}[Post-annuitization fixed habit]\label{ass:frozen_habit_vit}
At the annuitization time $\tau_a$, the habit process $Z_s$ is frozen at its current level $Z_{\tau_a}$ and remains constant for all $s\ge\tau_a$. Consequently, in the post-annuitization region, the consumption-to-habit ratio is $\kappa=k(V_{\tau_a})\,y_{\tau_a}$, and the post-annuitization value function depends on retained wealth through homothetic scaling.
\end{assumption}

\begin{remark}[Post-annuitization value function]\label{rem:post_annuity_value}
\noindent
At $\tau_a$ wealth $X_{\tau_a}$ is irreversibly converted into a life
annuity and labor supply ceases. Let
\begin{equation}\label{eq:annuity_factors}
  \ddot a_\lambda(v)=\int_0^\infty e^{-\lambda s}\,{}_{s}p(v)\,\mathrm{d}s,
  \qquad \lambda\in\{r,\beta\},
  \qquad
  {}_{s}p(v)=\mathbb{P}_v(\tau_d>s),
\end{equation}
where $\mathbb{P}_v$ denotes the law of vitality started at $v$. On $\{\tau_a<\tau_d\}$, the strong Markov property of vitality at the stopping time $\tau_a$ gives ${}_{s}p(V_{\tau_a})$ as the probability of surviving a further $s$ years after purchase.
The annuity is priced under the objective survival probabilities and the
market rate $r$, not the subjective rate $\beta$, consistent with
actuarial fairness; a balance $X$ therefore purchases the stream
$X/\ddot a_r(v)$, so the payout rate is
\begin{equation}\label{eq:fair_payout}
  k(v)=\frac{1}{\ddot a_r(v)} .
\end{equation}
Lower vitality implies a shorter expected remaining lifetime, a smaller $\ddot a_r$, and hence a higher payout rate. The agent, by contrast, values the purchased stream at the subjective rate $\beta$, so the utility of the annuity uses $\ddot a_\beta$.

Under Assumption~\ref{ass:frozen_habit_vit} the ratio $\kappa=k(v)\,y$ is constant and $b\equiv0$, so \eqref{eqn:utility_fun_2:vitality} reduces to $\kappa^{1-\gamma}/(1-\gamma)$ and
\begin{equation}\label{eq:G_reduced}
  G(y,v)=\frac{\bigl(k(v)\,y\bigr)^{1-\gamma}}{1-\gamma}\,\ddot a_\beta(v)
        =\frac{y^{1-\gamma}}{1-\gamma}\,g(v),
  \qquad
  g(v):=\ddot a_r(v)^{\gamma-1}\,\ddot a_\beta(v),
\end{equation}
the second equality by \eqref{eq:fair_payout}. The two factors in \eqref{eq:annuity_factors} coincide only when $\beta=r$. Since $\kappa=k(v)y$ must respect the consumption floor
\eqref{eq:consumption_floor}, annuitization is feasible only where
\begin{equation}\label{eq:annuity_feasible}
  y \ \ge\ \alpha\,\ddot a_r(v) .
\end{equation}
Equation \eqref{eq:G_reduced} is the obstacle against which the continuation value is compared in \eqref{eq:HJB_vitality_clean}, available only on the feasible set \eqref{eq:annuity_feasible}; Appendix~\ref{app:annuity_vitality} computes $\ddot a_r$ and
$\ddot a_\beta$ from the vitality-based survival probabilities.
\end{remark}

\subsection{The optimization problem}\label{sec:optimization_vitality}
\noindent The agent chooses $(p_t,\kappa_t,b_t)$ and an annuitization time $\tau_a$. With $\tau=\min(\tau_d,\tau_a)$ the earlier of death and annuitization, the objective is
\begin{equation}\label{eq:objective_vitality_clean}
H(y,v)=\sup_{(p,\kappa,b,\tau_a)\in\mathcal{A}(0,y,v)}
\mathbb{E}_{y,v}\!\left[
\int_{0}^{\tau}e^{-\beta s}\,U(\kappa_s,b_s)\,\mathrm{d}s
+e^{-\beta\tau_a}\mathbf{1}_{\{\tau_a<\tau_d\}}\,G(y_{\tau_a},V_{\tau_a})
\right],
\end{equation}
with $\beta>0$ the subjective time-preference rate and $G$ as in Remark~\ref{rem:post_annuity_value}.

\begin{proposition}[Hamilton-Jacobi-Bellman variational inequality]
\label{sec:HJB_vitality}
Let $H$ denote the value function of \eqref{eq:objective_vitality_clean}
on $(y,v)\in(0,\infty)^{2}$. For any $\phi\in C^{2}((0,\infty)^2)$ let
\begin{align}
\mathcal{L}^{p,\kappa,b}\phi
&=\phi_y\bigl[(r+\tilde\rho)y+py(\mu-r)-\kappa(1+\tilde\rho y)+wb\bigr]
  -\delta\,\phi_v
  +\tfrac12\sigma^{2}p^{2}y^{2}\,\phi_{yy}
  +\tfrac12\sigma_V^{2}\,\phi_{vv}
\label{eq:generator_vitality}
\end{align}
be the controlled generator of $(y_t,V_t)$, and write
\[
  \mathcal{M}[\phi]
  :=\sup_{p,\;\kappa\ge\alpha,\;0\le b\le\bar b}
    \Bigl[U(\kappa,b)-\beta \phi+\mathcal{L}^{p,\kappa,b}\phi\Bigr].
\]
Because annuitization is feasible only where $y\ge\alpha\,\ddot a_r(v)$ \eqref{eq:annuity_feasible}, the obstacle is available only on that set. The formal dynamic programming equation for $H$ in the viable interior is
\begin{equation}\label{eq:HJB_vitality_clean}
\begin{cases}
\mathcal{M}[H]=0, & 0<y<\alpha\,\ddot a_r(v),\\[4pt]
\max\bigl\{\mathcal{M}[H],\; G-H\bigr\}=0, & y\ge\alpha\,\ddot a_r(v),
\end{cases}
\end{equation}
with the state constraint at $y=0$ and killing at $v=0$, that is, the Dirichlet boundary condition $H(y,0)=0$ for all $y>0$.
\end{proposition}

\noindent On the continuation region $\mathcal{M}[H]=0$, either because $G-H<0$ or because annuitization is infeasible ($y<\alpha\,\ddot a_r(v)$); on the annuitization region, which is
contained in the feasible set $\{y\ge\alpha\,\ddot a_r(v)\}$, $H=G$ and $\mathcal{M}[H]\le0$. Death occurs at $\tau_d=\inf\{t:V_t\le0\}$, and the absorbing state $v=0$ carries the
Dirichlet condition below because there is no bequest (Assumption~\ref{ass:no_bequest_vit}). Since the generator \eqref{eq:generator_vitality} is second-order in $v$ on $(0,\infty)$, the
absence of a bequest specifies the boundary value rather than removing the boundary condition:
\begin{equation}\label{eq:death_BC}
  H(y,0)=0\qquad\text{for all }y>0.
\end{equation}

\begin{proposition}[A lower bound for immediate annuitization]\label{prop:lower_bound_annuitization}
Let $w\bar b\ge\alpha$. Fix $b_0\in[0,\bar b]$ with $\kappa_0:=wb_0\ge\alpha$, and write $m:=\kappa_0(1-b_0)^{\psi}$. Then for every $v>0$,
\begin{equation}\label{eq:H_lower_bound}
  H(y,v)\ \ge\ \frac{m^{1-\gamma}}{1-\gamma}\,\ddot a_\beta(v),\qquad y\ge0,
\end{equation}
and immediate annuitization is strictly suboptimal at every feasible $(y,v)$ with
\begin{equation}\label{eq:lower_bound_region}
  \alpha\,\ddot a_r(v)\ \le\ y\ <\ m\,\ddot a_r(v).
\end{equation}
The largest bound of this form is obtained at $b_0=\min\{\max\{1/(1+\psi),\,\alpha/w\},\,\bar b\}$.
\end{proposition}

\begin{proof}
Take $p\equiv0$, $b\equiv b_0$, $\kappa\equiv\kappa_0$ until death, and $\tau_a=\infty$. By \eqref{eq:y_dynamics_clean},
\[
  \mathrm{d}y_t=\bigl[(r+\tilde\rho)y_t-\kappa_0(1+\tilde\rho y_t)+wb_0\bigr]\mathrm{d}t
  =\bigl[r+\tilde\rho(1-\kappa_0)\bigr]y_t\,\mathrm{d}t,
\]
so $y_t=y\exp\{[r+\tilde\rho(1-\kappa_0)]t\}\ge0$. Conditions (i)-(iv) of Definition~\ref{admissible:vitality} hold. Condition (v) applies only on $\{\tau_a<\tau_d\}$, which is empty when $\tau_a=\infty$. The strategy is therefore admissible, and $\tau=\tau_d$. The flow utility is the constant $U(\kappa_0,b_0)=m^{1-\gamma}/(1-\gamma)$, and by Fubini's theorem and \eqref{eq:annuity_factors},
\[
  \mathbb{E}_{y,v}\!\left[\int_0^{\tau_d}e^{-\beta s}\,\mathrm{d}s\right]
  =\int_0^\infty e^{-\beta s}\,{}_{s}p(v)\,\mathrm{d}s=\ddot a_\beta(v).
\]
This gives \eqref{eq:H_lower_bound}. Immediate annuitization yields $G(y,v)=U\bigl(y/\ddot a_r(v),0\bigr)\ddot a_\beta(v)$ by \eqref{eq:G_reduced}. For $v>0$, $\ddot a_\beta(v)>0$, and $x\mapsto x^{1-\gamma}/(1-\gamma)$ is strictly increasing on $(0,\infty)$. Hence $y/\ddot a_r(v)<m$ implies $G(y,v)<m^{1-\gamma}\ddot a_\beta(v)/(1-\gamma)\le H(y,v)$. Finally, $b\mapsto b(1-b)^{\psi}$ is increasing on $[0,1/(1+\psi)]$ and decreasing on $[1/(1+\psi),1]$, which gives the maximizing $b_0$ over $[\alpha/w,\bar b]$.
\end{proof}

\noindent See Remark~\ref{rem:lower_bound_interpretation} for the economic interpretation of Proposition~\ref{prop:lower_bound_annuitization}.

\begin{lemma}[Properties of the candidate separable form]
\label{lem:candidate_separable}%
Suppose $H$ admits the representation
\begin{equation}\label{eq:ansatz_H}
  H(y,v)=\frac{y^{1-\gamma}}{1-\gamma}\,f(v),
  \qquad f>0,\; f\in C^{2}(0,\infty).
\end{equation}
Then:
\begin{enumerate}
  \item [(i)] For $y>0$, $H_{yy}<0$ and an unrestricted portfolio $p\in\mathbb{R}$, the portfolio first-order condition gives the first equality in
\begin{equation}\label{eq:merton_cancel_vit}
  p^{\star}
  =-\frac{\mu-r}{\sigma^{2}}\frac{H_y}{yH_{yy}}
  =\frac{\mu-r}{\gamma\sigma^{2}},
\end{equation}
The second equality uses \eqref{eq:ansatz_H}, which gives $H_y=y^{-\gamma}f(v)$ and $H_{yy}=-\gamma y^{-\gamma-1}f(v)$. The first equality in \eqref{eq:merton_cancel_vit} holds for any such $H$ and, by itself, does not imply separation; under \eqref{eq:ansatz_H}, however, $p^{\star}$ is independent of both $y$ and $v$, so the effects of habit and vitality enter through $f$ rather than
through the risky portfolio share.
  \item [(ii)] The maximizer of $(\kappa,b)\mapsto U(\kappa,b)-H_y(1+\tilde\rho y)\kappa+wH_yb$ over $\kappa\ge\alpha$, $b\in[0,\bar b]$ is unique, since this map is strictly concave for $\gamma>1$, and is characterized by
  \begin{align}
    U_\kappa(\kappa^{\star},b^{\star}) - H_y\,(1+\tilde\rho y) &
    \begin{cases}\le0, & \kappa^\star=\alpha,\\ =0, & \kappa^\star>\alpha,\end{cases}
      \label{eq:foc_kappa_vit}\\
    U_b(\kappa^{\star},b^{\star}) + w\,H_y &
    \begin{cases}\le0, & b^\star=0,\\ =0, & 0<b^\star<\bar b,\\ \ge0, & b^\star=\bar b.\end{cases}
      \label{eq:foc_b_vit}
  \end{align}
  When $\kappa^\star>\alpha$ and $0<b^\star<\bar b$, dividing the two first-order conditions yields
\begin{equation}\label{eq:mrs}
    1-b^{\star}=\frac{\psi\,(1+\tilde\rho y)}{w}\,\kappa^{\star}.
\end{equation}
If the floor binds, then $\kappa^\star=\alpha$, and labor is instead obtained from \eqref{eq:foc_b_vit} evaluated at $\kappa=\alpha$:
\[
1-b^\star=
\left(\frac{wH_y}{\psi\alpha^{1-\gamma}}\right)^{\!1/(\psi(1-\gamma)-1)},
\]
with the resulting value of $1-b^\star$ projected
onto $[1-\bar b,1]$.
  \item [(iii)] With $G$ as in \eqref{eq:G_reduced},
  \begin{equation}\label{eq:obstacle_factored}
    G(y,v)-H(y,v)=\frac{y^{1-\gamma}}{1-\gamma}\bigl(g(v)-f(v)\bigr),
  \end{equation}
  and since $y^{1-\gamma}/(1-\gamma)$ has constant sign on $y>0$ for every $\gamma\neq1$, the sign of \eqref{eq:obstacle_factored} does not depend  on $y$. Immediate exercise is available on the feasible set \eqref{eq:annuity_feasible}, so $H\ge G$ there, and for $\gamma>1$ this gives $f\le g$. Hence the exercise set is
  \begin{equation}\label{eq:exercise_set}
    \mathcal{S}=\bigl\{(y,v):\ y\ge\alpha\,\ddot a_r(v),\ f(v)=g(v)\bigr\},
  \end{equation}
  which depends on $y$ only through the feasibility constraint. If the vitality contact set $\{v:f(v)=g(v)\}$ is an interval with a single interior endpoint $v^*$, value matching holds at $v^*$. If smooth fit is justified there, $f'(v^*)=g'(v^*)$. A strict change of sign at $v^*$ may be studied for a separately extended continuation candidate. It cannot hold for $f-g$ when $f$ represents the value of the obstacle problem.
\end{enumerate}
\end{lemma}
\begin{proof}
Immediate from differentiation of \eqref{eq:ansatz_H} and
\eqref{eq:G_reduced}; see
Appendix~\ref{appendix:proof_prop:separable_vitality}.
\end{proof}

\begin{proposition}[Homothetic benchmark]\label{prop:benchmark_reduction}
Set $\tilde\rho=0$ and $b\equiv0$, and suppose the consumption floor is slack ($\kappa^{\star}>\alpha$) and annuitization is feasible ($y\ge\alpha\,\ddot a_r(v)$), so neither the floor $\kappa\ge\alpha$ nor the feasibility constraint \eqref{eq:annuity_feasible} binds. If, in addition, $H$ has the separable form \eqref{eq:ansatz_H} in this region, the maximizers are
\[
p^{\star}=\frac{\mu-r}{\gamma\sigma^{2}},
\qquad
\kappa^{\star}=y\,f(v)^{-1/\gamma}.
\]
This is a conditional reduction in the homothetic setting: slackness of the constraints in a region does not by itself establish that $H$ is homogeneous in $y$. Substituting \eqref{eq:ansatz_H} into \eqref{eq:HJB_vitality_clean} gives the free-boundary problem for $f$. For $\gamma>1$, the factor $y^{1-\gamma}/(1-\gamma)$ is negative, so division by this factor reverses the variational inequality. The resulting equation is
\begin{equation}\label{eq:reduced_ODE}
  \min\Bigl\{
  \tfrac12\sigma_V^{2}f''(v)-\delta f'(v)-\Lambda f(v)
  +\gamma f(v)^{1-1/\gamma},\;
  g(v)-f(v)\Bigr\}=0,
\end{equation}
and the continuation region is $\{v:f(v)<g(v)\}$. For $0<\gamma<1$, the same steps give formally the variational inequality with $\max$ in place of $\min$, provided the value is finite. The parameter $\Lambda$ is defined in \eqref{eq:param_restrictions}. If the vitality contact set is an interval with a single interior endpoint $v^*$, as in Lemma~\ref{lem:candidate_separable}(iii), the boundary conditions are
\begin{equation}
f(0)=0,\qquad
f(v^{*})=g(v^{*}),\qquad
f'(v^{*})=g'(v^{*}),
\label{eq:smooth_fit}
\end{equation}
where the first condition follows from \eqref{eq:death_BC}, the second is value matching, and the third is smooth fit, which holds if it is justified at $v^*$. We also require a suitable growth condition as $v\to\infty$. Since $g(0)=0$, the obstacle agrees with the boundary condition at zero.
The existence of a solution to this free-boundary problem remains an open question.

Assume that continuation holds for all sufficiently large $v$ and that $f(v)\to f_\infty>0$, $f'(v)\to0$ and $f''(v)\to0$ as $v\to\infty$. Then the stationary equation gives
\begin{equation}\label{eq:f_infty}
  \Lambda f_\infty=\gamma f_\infty^{1-1/\gamma}
  \quad\Longrightarrow\quad
  f_\infty=\Bigl(\frac{\gamma}{\Lambda}\Bigr)^\gamma,
  \qquad
  \kappa^{\star}\longrightarrow \frac{\Lambda}{\gamma}\,y.
\end{equation}
This gives the unconstrained homothetic benchmark. When the consumption floor binds, the optimal consumption rate is $\kappa^{\star}=\alpha$. When $y<\alpha\,\ddot a_r(v)$, annuitization is infeasible, and the benchmark does not apply in that region.
\end{proposition}

\begin{remark}[Scope of separability and the annuitization boundary]
\label{rem:separability_scope}
By Lemma~\ref{lem:candidate_separable}(iii), if $H$ is separable, the exercise set $\mathcal{S}$ in \eqref{eq:exercise_set} is determined by vitality and the feasibility constraint, and the agent annuitizes when $(y_t,V_t)$ enters $\mathcal{S}$. Beyond feasibility, wealth affects the annuitization decision only when \eqref{eq:ansatz_H} does not hold. We consider four sources of this wealth dependence.
\begin{enumerate}
  \item [(i)] The term $wb$ in \eqref{eq:generator_vitality} is of degree zero in $y$ whenever $b>0$. Its relative contribution to the drift is $O(wb/y)$, largest at low wealth-to-habit ratios.
  \item [(ii)] The factor $(1+\tilde\rho y)$ in \eqref{eq:foc_kappa_vit} makes the shadow price of consumption depend on $y$. The consumption term $\kappa^{\star}(1+\tilde\rho y)$ in the drift is then not homogeneous of degree one in $y$.
  \item [(iii)] The constraint $\kappa\ge\alpha$ is a constant lower bound on a ratio variable. Where it binds, $\kappa^{\star}=\alpha$ and the drift contains the degree-zero term $-\alpha$. This term is of order one and cannot be treated as a small perturbation.
  \item [(iv)] Where $b^{\star}=\bar b$ binds, labor income is pinned at $w\bar b$ and item (i) applies with $b=\bar b$.\footnote{Mechanisms (iii) and (iv) have no closed-form expansion. Section~\ref{Numerical_Implementation_vitality} uses the frozen-$\chi$ continuation proxy with an imposed annuitization threshold to illustrate the effects of the consumption floor, human capital, and habit persistence. A full numerical solution of the two-dimensional variational inequality \eqref{eq:HJB_vitality_clean} over $(y,v)$ for the annuitization boundary would be a valuable extension, but is beyond the scope of this paper.}
\end{enumerate}
\end{remark}

\begin{remark}[Linearization via fixed flow payoff]\label{rem:chi_determination}
Let the maximized flow payoff of \eqref{eq:reduced_ODE} be
\begin{equation}\label{eq:chi_def}
  \chi(v)=\gamma\,f(v)^{1-1/\gamma},
\end{equation}
so that on the continuation region
\begin{equation}\label{eq:ODE_f:vitality}
  -\frac{\sigma_V^{2}}{2}f''(v)+\delta f'(v)+\Lambda f(v)=\chi(v).
\end{equation}
\noindent Since $\chi$ depends on $f$, equation \eqref{eq:ODE_f:vitality} is nonlinear. The transformation $f=\varphi^\gamma$ removes the power of $f$, although the resulting equation still contains the nonlinear term $\varphi'^2/\varphi$ when $\sigma_V>0$. We therefore construct an explicit approximation by fixing $\chi$ at a constant value. Under this specification, equation \eqref{eq:ODE_f:vitality} becomes a linear ODE with constant coefficients, admitting the closed-form solution given in Proposition~\ref{prop:explicit_f_solution}. This approach can also be viewed as a fixed-point iteration, with $\chi_{n+1}=\gamma f_n^{1-1/\gamma}$ updated using the previous solution. We use the frozen-$\chi$ solution as a continuation proxy, denoted by $\widehat H$. 
Remark~\ref{rem:piecewise_f} discusses the choice of the frozen payoff across labor regions.
\end{remark}

\begin{proposition}[Explicit Solution under Frozen $\chi$]\label{prop:explicit_f_solution}
Fix $\chi>0$ and let $f$ solve
\begin{equation}
-\frac{\sigma_V^{2}}{2} f''(v) + \delta f'(v) + \Lambda f(v) = \chi,
\label{eq:ODE_f_prop}
\end{equation}
subject to
\begin{equation}\label{eq:f_zero_bc}
\lim_{v\to\infty} f(v) = \frac{\chi}{\Lambda}, \qquad f(0) = 0 .
\end{equation}
Then the unique solution of \eqref{eq:ODE_f_prop} is
\begin{equation}
f(v) = \frac{\chi}{\Lambda}\Bigl(1 - e^{k_1 v}\Bigr),
\qquad
k_1 = \frac{\delta - \sqrt{\delta^{2} + 2\sigma_V^{2}\Lambda}}{\sigma_V^{2}} < 0 .
\label{eq:f_explicit_prop}
\end{equation}
\end{proposition}
\begin{proof}
Equation \eqref{eq:ODE_f_prop} is linear with constant coefficients and
characteristic equation $-\tfrac12\sigma_V^{2}k^{2}+\delta k+\Lambda=0$,
with roots
$k_{1,2}=\bigl(\delta\pm\sqrt{\delta^{2}+2\sigma_V^{2}\Lambda}\bigr)/\sigma_V^{2}$
satisfying $k_1<0<k_2$ because $\Lambda>0$. The general solution is
$f=C_1e^{k_1v}+C_2e^{k_2v}+\chi/\Lambda$; the condition at infinity forces
$C_2=0$, and $f(0)=0$ gives $C_1=-\chi/\Lambda$.
\end{proof}

\begin{lemma}[Failure of smooth fit at a crossing of \eqref{eq:f_explicit_prop}]\label{lem:no_smooth_fit_frozen}
Let $\gamma>1$, fix $\chi>0$, and let $f$ be given by \eqref{eq:f_explicit_prop}. For a discount rate $\lambda>0$ write $q_\lambda:=\bigl(\sqrt{\delta^2+2\sigma_V^2\lambda}-\delta\bigr)/\sigma_V^2$ (with $q_\lambda=\lambda/\delta$ when $\sigma_V=0$), so that $\ddot a_\lambda(v)=(1-e^{-q_\lambda v})/\lambda$ (Appendix~\ref{app:annuity_vitality}) and $f=\chi\,\ddot a_\Lambda$. Then, for every $v>0$,
\[
\frac{g'(v)}{g(v)}>\frac{f'(v)}{f(v)} .
\]

Consequently, $f$ and $g$ cannot satisfy both value matching and smooth fit in \eqref{eq:smooth_fit} at any $v^*>0$, and a crossing $f(v)=g(v)$ of \eqref{eq:f_explicit_prop} is not a smooth-fit point. The multiplier $f=\chi\,\ddot a_\Lambda$ is obtained by solving the linear continuation equation \eqref{eq:ODE_f_prop} on the entire positive half-line. In a stopping problem the continuation equation holds only on the continuation set, and its integration constant may be determined at a free boundary. The lemma does not exclude smooth fit for such a solution.
\end{lemma}
\begin{proof}
Let $h(q,v):=q/(e^{qv}-1)$. Then $\ddot a_\lambda'/\ddot a_\lambda=h(q_\lambda,v)$, so $f'/f=h(q_\Lambda,v)$ and, by \eqref{eq:G_reduced}, $g'/g=(\gamma-1)h(q_r,v)+h(q_\beta,v)$. For fixed $v>0$, $h(\cdot,v)$ is strictly decreasing on $(0,\infty)$, and $q_\lambda$ is strictly increasing in $\lambda$. For $\gamma>1$, $\Lambda-\beta=(\gamma-1)\bigl(r+(\mu-r)^2/(2\gamma\sigma^2)\bigr)>0$, so $h(q_\beta,v)>h(q_\Lambda,v)$, and $(\gamma-1)h(q_r,v)>0$. Hence $g'/g>f'/f$. If $f(v^*)=g(v^*)>0$, then $f'(v^*)<g'(v^*)$.
\end{proof}

\begin{remark}[Deterministic mortality limit] %
As $\sigma_V\to0$ the root satisfies $k_1\to-\Lambda/\delta$, so
\[
f(v)\longrightarrow\frac{\chi}{\Lambda}
      \Bigl(1-e^{-\frac{\Lambda}{\delta}v}\Bigr).
\]
With $t^{*}=v/\delta$ the remaining deterministic lifetime, the factor $e^{-\Lambda t^{*}}$ is the risk-adjusted discounted value of a unit payoff at death and $\chi/\Lambda$ is the limit of $f$ as $v\to\infty$. 
When $\sigma_V=0$, vitality declines linearly and the
remaining lifetime is deterministic. The limiting multiplier $\chi/\Lambda$ generally differs
from the stationary multiplier $f_\infty$ in
\eqref{eq:f_infty} of the nonlinear homothetic benchmark.
\end{remark}

\begin{definition}[Labor-constraint threshold]\label{def:tilde_y_vitality}
Fix \(v>0\) and a common frozen payoff \(\chi>0\). Let \(b^{\rm cont}(y,v)\) denote the labor component of the joint maximizer in Lemma~\ref{lem:candidate_separable}(ii), evaluated at the continuation proxy with marginal value \(\widehat H_y(y,v)=\chi\ddot a_\Lambda(v)y^{-\gamma}\). The labor-constraint threshold is defined by
\[
\tilde y(v):=\inf\{y>0:b^{\rm cont}(y,v)<\bar b\},
\]
with the convention that \(\inf\varnothing=\infty\).
\end{definition}
For fixed $v>0$, continuation labor supply $b^{\rm cont}(y,v)$ is continuous and nonincreasing in $y$. With a slack floor at the transition, the threshold satisfies \eqref{eq:tilde_y_def}  in the deterministic case and its analogue in Appendix~\ref{appendix:proof_value_function_and_stochastic_policies} in the stochastic case. When the floor binds at the transition, impose equality in \eqref{eq:foc_b_vit} at $\kappa=\alpha$ and $b=\bar b$.

\begin{definition}[Prescribed annuitization threshold]\label{def:y_star_vitality} %
Let $y_{\rm ill}>0$ be the target wealth-to-habit ratio for annuitization in the numerical illustrations. Subject to the feasibility condition \eqref{eq:annuity_feasible}, the purchase threshold is
\begin{equation}\label{eq:Y_ill}
  Y_{\mathrm{ill}}(v):=\max\bigl\{y_{\mathrm{ill}},\,\alpha\,\ddot a_r(v)\bigr\}.
\end{equation}
\end{definition}

The agent annuitizes under the prescribed rule for $y\geq Y_{\rm ill}(v)$. For $0<y<Y_{\rm ill}(v)$, labor equals $\bar b$ for $y\leq\tilde y(v)$ and falls below $\bar b$ for $y>\tilde y(v)$. Thus, if $Y_{\rm ill}(v)\leq\tilde y(v)$, labor remains at the cap throughout continuation. The optimal stopping boundary of the full model remains undetermined.

\begin{remark}[Vitality multiplier]\label{rem:piecewise_f}
Within each labor region the continuation proxy takes the form
\eqref{eq:ansatz_H} with a region-specific multiplier,
\begin{equation}
f(v)=
\begin{cases}
f_{\bar{b}}(v),      & y < \min\{\tilde{y}(v),Y_{\mathrm{ill}}(v)\}, \\[4pt]
f_{\mathrm{int}}(v), & \tilde{y}(v) \le y < Y_{\mathrm{ill}}(v),
\end{cases}
\label{eq:piecewise_f}
\end{equation}
given by \eqref{eq:f_explicit_prop} with frozen payoff $\chi_{\bar b}$ or $\chi_{\mathrm{int}}$. The value function does not satisfy \eqref{eq:ansatz_H} on all of $y>0$. For each fixed $v>0$, \eqref{eq:H_lower_bound} gives a finite lower bound for $H(y,v)$, uniform in $y\ge0$, whereas for $\gamma>1$ and $f(v)>0$ the expression in \eqref{eq:ansatz_H} tends to $-\infty$ as $y\downarrow0$. 
Since $f_j(v)=\chi_j\ddot a_\Lambda(v)$, the two continuation formulas agree at the labor threshold only if $\chi_{\bar b}=\chi_{\rm int}$. With unequal payoffs they are separate regional candidates, each subject to the conditions of Lemma~\ref{lem:candidate_separable}(ii). For the single labor threshold and the piecewise policies below, we assume $\chi_{\bar b}=\chi_{\rm int}=\chi>0$ throughout. This assumption does not ensure value matching with $G$ at $Y_{\rm ill}(v)$.
\end{remark}

\noindent We first consider the \emph{deterministic-mortality} case $\sigma_V=0$, in which vitality declines linearly, $V_t=v-\delta t$, and death occurs at the fixed time $\tau_d=v/\delta$. This is the vitality counterpart of a deterministic remaining lifetime and serves as the benchmark against which the stochastic case $\sigma_V>0$ is compared; the continuation proxy and the pointwise maximizers in this case are termed \emph{deterministic}.

\begin{theorem}[Deterministic-vitality benchmark approximation]\label{thm:value_function_deterministic} Under Definition~\ref{admissible:vitality}, deterministic mortality ($\sigma_V=0$), and the frozen-$\chi$ approximation of Remark~\ref{rem:chi_determination}, the continuation proxy is separable within each region,
$\widehat H^{(0)}(y,v)=\frac{y^{1-\gamma}}{1-\gamma}f^{(0)}_j(v)$, with
\begin{equation}
f^{(0)}_j(v)=\frac{\chi_j}{\Lambda}
             \Bigl(1-e^{-\frac{\Lambda}{\delta}v}\Bigr),
\qquad j\in\{\bar b,\mathrm{int}\},
\label{eq:f_deterministic_limit}
\end{equation}
so that
\begin{equation}
\widehat H^{(0)}(y,v)=
\begin{cases}
\displaystyle\frac{y^{1-\gamma}}{1-\gamma}\,f^{(0)}_{\bar{b}}(v),
  & y < \min\{\tilde{y}^{(0)}(v),Y_{\mathrm{ill}}(v)\}, \\[10pt]
\displaystyle\frac{y^{1-\gamma}}{1-\gamma}\,f^{(0)}_{\mathrm{int}}(v),
  & \tilde{y}^{(0)}(v) \le y < Y_{\mathrm{ill}}(v), \\[10pt]
\displaystyle\frac{y^{1-\gamma}}{1-\gamma}\,g(v),
  & y \ge Y_{\mathrm{ill}}(v) ,
\end{cases}
\label{eq:H_deterministic_piecewise}
\end{equation}
where $\tilde y^{(0)}(v)$ is the labor threshold of Definition~\ref{def:tilde_y_vitality} and $Y_{\mathrm{ill}}(v)$ is the purchase threshold of Definition~\ref{def:y_star_vitality}, not a free boundary of the full non-separable problem. When $\sigma_V=0$ we have $V_t=v-\delta t$ and $\tau_d=v/\delta$, so $\ddot a_\lambda(v)=(1-e^{-\lambda v/\delta})/\lambda$ and $g$ is available in closed form. As established in Remark~\ref{rem:piecewise_f}, $\widehat H^{(0)}$ is the frozen-$\chi$ continuation proxy, not the value function $H$ of the full
non-separable problem. Equations \eqref{eq:H_deterministic_piecewise}-\eqref{eq:p_star_deterministic} give regional expressions and pointwise maximizers. They do not compute the expected payoff of following these policies.
\end{theorem}

\begin{theorem}[Deterministic-vitality benchmark policies]\label{thm:optimal_policies_deterministic}
Under the conditions of Theorem~\ref{thm:value_function_deterministic},
suppose that $\gamma>1$ and $\chi_{\bar b}=\chi_{\mathrm{int}}=\chi>0$.
For fixed $v>0$, let $\tilde y^{(0)}(v)$ and
$Y_{\mathrm{ill}}(v)$ denote the thresholds of
Definitions~\ref{def:tilde_y_vitality} and~\ref{def:y_star_vitality}, respectively.   %
For $0<y<Y_{\mathrm{ill}}(v)$, the pointwise maximizers
of the Hamiltonian evaluated at the continuation proxy
$\widehat H^{(0)}$ are given below, together with the
prescribed policies upon annuitization for
$y\geq Y_{\mathrm{ill}}(v)$.
\begin{align}
\kappa^{*(0)}(y)&=
\begin{cases}
\displaystyle
\max\!\left\{ \alpha,\ \left[
\frac{f^{(0)}_{\bar{b}}(v)\,y^{-\gamma}(1+\tilde{\rho}y)}
     {\bigl(1-\bar{b}\bigr)^{\psi(1-\gamma)}}
\right]^{-1/\gamma}\right\}, \qquad\qquad\qquad
&  y < \min\{\tilde{y}^{(0)}(v),Y_{\mathrm{ill}}(v)\}, \\[12pt]
\displaystyle
\max\!\left\{\alpha,\ \left[
\frac{f^{(0)}_{\mathrm{int}}(v)\,y^{-\gamma}(1+\tilde{\rho}y)}
     {\bigl(1-b^{*(0)}(y)\bigr)^{\psi(1-\gamma)}}
\right]^{-1/\gamma}\right\},
& \tilde{y}^{(0)}(v) \le y < Y_{\mathrm{ill}}(v), \\[12pt]
k(v)\,y,
& y \ge Y_{\mathrm{ill}}(v),
\end{cases} 
\label{eq:kappa_star_deterministic} \\[12pt]
b^{*(0)}(y)&=
\begin{cases}
\bar{b},
& y < \min\{\tilde{y}^{(0)}(v),Y_{\mathrm{ill}}(v)\}, \\[12pt]
\displaystyle
\max\!\left\{0,\ 1 -
\left[
\frac{f^{(0)}_{\mathrm{int}}(v)\,y^{-\gamma}(1+\tilde{\rho}y)^{1-\gamma}\,w^{\gamma}}
     {\psi^{\gamma}}
\right]^{\frac{1}{\psi(1-\gamma)-\gamma}}\right\},
& \tilde{y}^{(0)}(v) \le y < Y_{\mathrm{ill}}(v), \\[12pt]
0,
& y \ge Y_{\mathrm{ill}}(v),
\end{cases}
\label{eq:b_star_deterministic} 
\end{align}
and
\begin{align}
p^{*(0)}(y) &=
\begin{cases}
\dfrac{\mu - r}{\gamma \sigma^2}, & y < Y_{\mathrm{ill}}(v), \\[8pt]
0, & y \ge Y_{\mathrm{ill}}(v).
\end{cases} 
\label{eq:p_star_deterministic} 
\end{align}
The middle branch of \eqref{eq:b_star_deterministic}
applies when the consumption floor is slack.
When the floor binds, $\kappa^{*(0)}=\alpha$ and labor
is determined by Lemma~\ref{lem:candidate_separable}(ii)
at $\kappa=\alpha$.
\end{theorem}
\begin{proof}
See Appendix~\ref{appendix:proof_optimal_policies_vitality}.
\end{proof}

\begin{remark}[Annuitization time under the benchmark]

Under exact separability the agent annuitizes when $(y_t,V_t)$ enters the exercise set $\mathcal{S}$ of \eqref{eq:exercise_set}. By Lemma~\ref{lem:no_smooth_fit_frozen}, a crossing of the whole-line frozen-$\chi$ solution \eqref{eq:f_explicit_prop} with $g$ is not a smooth-fit point, so the frozen-$\chi$ proxy does not locate the boundary of $\mathcal{S}$. For the illustrations we prescribe the switch
\begin{equation}
\tau_a^{\mathrm{ill}} = \inf\{\,0\le t<\tau_d:\ y_t\ge\max\bigl(y_{\mathrm{ill}},\,\alpha\,\ddot a_r(V_t)\bigr)\,\},
\qquad \inf\varnothing=\infty,
\qquad \tau=\min(\tau_d,\tau_a^{\mathrm{ill}}),
\label{eq:tau_ill}
\end{equation}
which satisfies the feasibility condition \eqref{eq:admissible_purchase}. The level $y_{\mathrm{ill}}$ is imposed and does not represent the optimal stopping boundary for the full non-separable problem. The location of that boundary remains undetermined.
\end{remark}

\begin{theorem}[Stochastic-vitality benchmark approximation]\label{thm:value_function_stochastic}
Under Definition~\ref{admissible:vitality}, $\sigma_V>0$, and the frozen-$\chi$ approximation of Remark~\ref{rem:chi_determination}, the continuation proxy is separable within each region and piecewise in $y$,
\begin{equation}
\widehat H^{(\sigma_V)}(y,v)=
\begin{cases}
\displaystyle\frac{y^{1-\gamma}}{1-\gamma}\,f_{\bar{b}}^{(\sigma_V)}(v),
  & y < \min\{\tilde{y}^{(\sigma_V)}(v),Y_{\mathrm{ill}}(v)\}, \\[10pt]
\displaystyle\frac{y^{1-\gamma}}{1-\gamma}\,f_{\mathrm{int}}^{(\sigma_V)}(v),
  & \tilde{y}^{(\sigma_V)}(v) \le y < Y_{\mathrm{ill}}(v), \\[10pt]
\displaystyle\frac{y^{1-\gamma}}{1-\gamma}\,g(v),
  & y \ge Y_{\mathrm{ill}}(v),
\end{cases}
\label{eq:H_stochastic_piecewise}
\end{equation}
with $g$ as in \eqref{eq:G_reduced} and $f^{(\sigma_V)}_j$ given by \eqref{eq:f_explicit_prop}, $\tilde y^{(\sigma_V)}(v)$ the labor threshold of Definition~\ref{def:tilde_y_vitality}, and $Y_{\mathrm{ill}}(v)$ the purchase threshold of Definition~\ref{def:y_star_vitality}. As in the deterministic case, this is the frozen-$\chi$ continuation proxy, not the value function $H$ of the full non-separable problem (Remark~\ref{rem:piecewise_f}), and \eqref{eq:H_stochastic_piecewise} does not compute the expected payoff of following the associated policies.
\end{theorem}

\begin{corollary}[Benchmark policies under stochastic vitality]
\label{cor:optimal_policies_stochastic}
For $\sigma_V>0$ the benchmark policy formulas are \eqref{eq:kappa_star_deterministic}-\eqref{eq:p_star_deterministic} with $f^{(0)}_j$ replaced by $f^{(\sigma_V)}_j$, $j\in\{\bar b,\mathrm{int}\}$, and $\tilde y^{(0)}$ replaced by $\tilde y^{(\sigma_V)}$, with the same purchase threshold $Y_{\mathrm{ill}}(v)$, where $\tau_d$ is the random time of death given by the first passage of vitality to zero.
\end{corollary}

\begin{proof}
See Appendix~\ref{appendix:proof_value_function_and_stochastic_policies}.
\end{proof}

\section{Numerical results and illustrations}\label{Numerical_Implementation_vitality}
\noindent
We consider an individual entering the model at age 60,
as in \citet{gao2022optimal} and
\citet{birungi2026habit}.  Related work examines the timing of annuitization after retirement
\citep{gerrard2012choosing}, retirement products under subjective
mortality beliefs \citep{chen2021optimal}, and retirement choice with
aspirational utility \citep{li2025optimal}. 
Unless otherwise noted, the benchmark market parameters are
\( r = 0.02 \), \( \mu = 0.07 \), \( \sigma = 0.20 \), giving a market price of risk \( \nu = (\mu-r)/\sigma = 0.25 \).
Preferences are CRRA with risk aversion \( \gamma = 2.0 \), leisure weight \( \psi = 0.5 \), time-preference rate \( \beta = 0.03 \), the wage rate is \( w = 10.0 \), and the maximum labor supply is \( \bar{b} = 0.8 \). Habit-formation parameters are set to \( \tilde\rho = 0.1 \) and \( \alpha = 0.5 \). The policies and quantities below are computed from the frozen-$\chi$ continuation proxy $\widehat H$ of Section~\ref{sec:optimization_vitality}, using the calibration and parameter ranges in the figures. Where a value of the frozen payoff is needed, we use the common normalization $\chi_{\bar b}=\chi_{\mathrm{int}}=\chi=1$; the levels of the policies depend on $\chi$, but their directions of change with $v$ and $\sigma_V$ do not. The choice $\chi=1$ is illustrative, and no accuracy bound is established for it.

\medskip
\noindent
Mortality is driven by the vitality process~\eqref{eq:vitality_SDE}, whose drift is taken constant at \( \delta = 0.03 \) for the baseline calibration.
The volatility parameter \( \sigma_V \) controls the degree of health uncertainty. In the deterministic limit \( \sigma_V=0 \), vitality declines along the linear path \( V_t = V_{60}-\delta t \), so death occurs with certainty at the fixed horizon \( \tau_d = V_{60}/\delta \); survival to any earlier age is then degenerate (equal to one before \( \tau_d \) and zero after), and the stochastic cases \( \sigma_V>0 \) are the ones of interest for survival heterogeneity. We therefore report the two stochastic volatilities \( \sigma_V \in \{0.15,\;0.30\} \) in the survival table below. The annuity payout rate \( k(v) \) is computed from the vitality-dependent annuity factor in Appendix~\ref{app:annuity_vitality}.

\subsection{Survival probabilities under vitality dynamics}
\noindent
In the vitality-based mortality framework, survival is determined by the first time the latent health reserve reaches zero~\eqref{eq:vitality_first_reaches_zero}.
Vitality follows the diffusion~\eqref{eq:vitality_SDE}, and death occurs at the first-passage time \( \tau_d \).

When vitality is deterministic (\( \sigma_V = 0 \)), the reserve decreases at the constant rate \( \delta \), so death occurs with certainty at \( \tau_d = V_{60}/\delta \); with \( V_{60}=1 \) and \( \delta=0.03 \) this is about \( 33.3 \) years, corresponding to certain death near age~\( 93 \). Survival is then a step function, equal to one before this horizon and zero after, and carries no cross-sectional dispersion. When vitality is stochastic (\( \sigma_V > 0 \)), random health shocks introduce heterogeneity in realized lifetimes: adverse shocks accelerate depletion, while favorable shocks prolong survival, and the survival curve becomes a genuine first-passage distribution.

For a vitality process started at a specified initial level \( v_0 \) at age \( x \), we compute the first-passage survival probability
\begin{equation}\label{eq:conditional_survival_probability}
S(t_0, t_1; v_0)= \mathbb{P}\!\left(\tau_d > t_1 \,\middle|\, V_{t_0} = v_0,\; \tau_d > t_0\right),
\end{equation}
the probability of surviving from age \( x \) to age \( y \) given vitality \( v_0 \) at age \( x \). Table~\ref{tab:combined_survival_reduced} reports these probabilities at ages
60, 70, 80, 90, and 100, computed from the first-passage survival function \eqref{eq:survival_vitality} of Appendix~\ref{app:annuity_vitality} by \emph{restarting} the vitality process from the specified level $v_x=V_{60}-\delta(x-60)$ at the starting age $x$. These entries are illustrative restarts, not the survival probabilities of the original cohort conditioned on survival to age $x$: genuine conditional survival would require integrating over the distribution of vitality \emph{among survivors}, which is shifted upward relative to the unconditional mean because survival selects for higher vitality. The unconditional-mean restart is therefore an illustrative device rather than a cohort-conditional calculation. Because the mean path reaches $v=0$ near age~93 ($v_{90}=0.10$, and $v_x<0$ for $x\gtrsim93$), no positive restart state exists beyond that age, and we restrict the starting ages in Table~\ref{tab:combined_survival_reduced} to $x\le90$.

\begin{table}[h!]
\centering
\caption{Illustrative restarted first-passage survival probabilities $S(x,y)$ under two vitality volatility levels: moderate volatility ($\sigma_V=0.15$) and high volatility ($\sigma_V=0.30$).}
\label{tab:combined_survival_reduced}

\renewcommand{\arraystretch}{1.2}
\scriptsize
\begin{tabular}{lccccc}
\toprule
\textbf{To Age $y=$ } & 60 & 70 & 80 & 90 & 100 \\
\midrule

From Age $x=60$&
$(1.00,1.00)$ &
$(0.89,0.60)$ &
$(0.60,0.39)$ &
$(0.40,0.28)$ &
$(0.27,0.22)$ \\

From Age $x=70$ &
-- &
$(1.00,1.00)$ &
$(0.69,0.43)$ &
$(0.39,0.26)$ &
$(0.24,0.19)$ \\

From Age $x=80$ &
-- & -- &
$(1.00,1.00)$ &
$(0.38,0.24)$ &
$(0.19,0.14)$ \\

From Age $x=90$ &
-- & -- & -- &
$(1.00,1.00)$ &
$(0.08,0.06)$ \\

\bottomrule
\end{tabular}

\vspace{6pt}
\footnotesize \textit{Note:} Higher vitality volatility lowers survival probabilities and increases the dispersion of remaining lifetimes over the parameter values considered.
\end{table}

Table~\ref{tab:combined_survival_reduced} gives the pairs $(S^{(0.15)},\, S^{(0.30)})$ for each entry, computed from the first-passage survival function \eqref{eq:survival_vitality} by restarting the vitality process at $v_x=V_{60}-\delta(x-60)$ for each starting age $x$. These values describe survival from the specified initial vitality level, rather than the conditional survival probabilities of the original cohort given survival to age $x$. We therefore restrict the starting ages to $x\le90$, for which $v_x>0$.

At $\sigma_V=0.15$, the survival curve is relatively smooth. At $\sigma_V=0.30$, survival probabilities are lower at each horizon reported in the table. The range of remaining lifetimes also widens as $\sigma_V$ increases. Adverse vitality shocks shorten some lifetimes, while favorable shocks allow others to survive beyond the deterministic trajectory.

The highest displayed starting age is $x=90$, with $v_{90}=0.10$, just above the absorbing barrier. The mean path reaches zero at about age~93. Beyond that age, survival from this starting state depends on sufficiently favorable vitality shocks. This accounts for the sharp decline in the conditional survival probabilities in the bottom row, where the results for the two volatility levels are also very close. These differences in survival affect annuity valuation and the timing of annuitization in the benchmark.

\begin{figure}[h!]
\centering
\begin{subfigure}{0.48\textwidth}
    \centering
    \includegraphics[width=\textwidth]{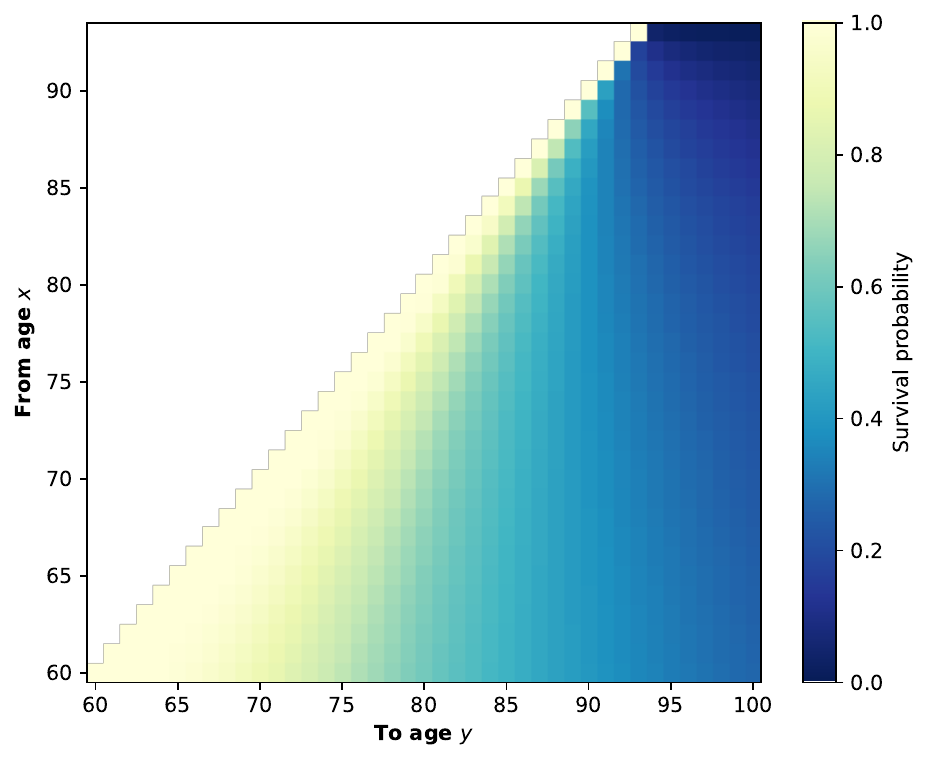}
    \caption{$\sigma_V = 0.15$}
\end{subfigure}
\hfill
\begin{subfigure}{0.48\textwidth}
    \centering
    \includegraphics[width=\textwidth]{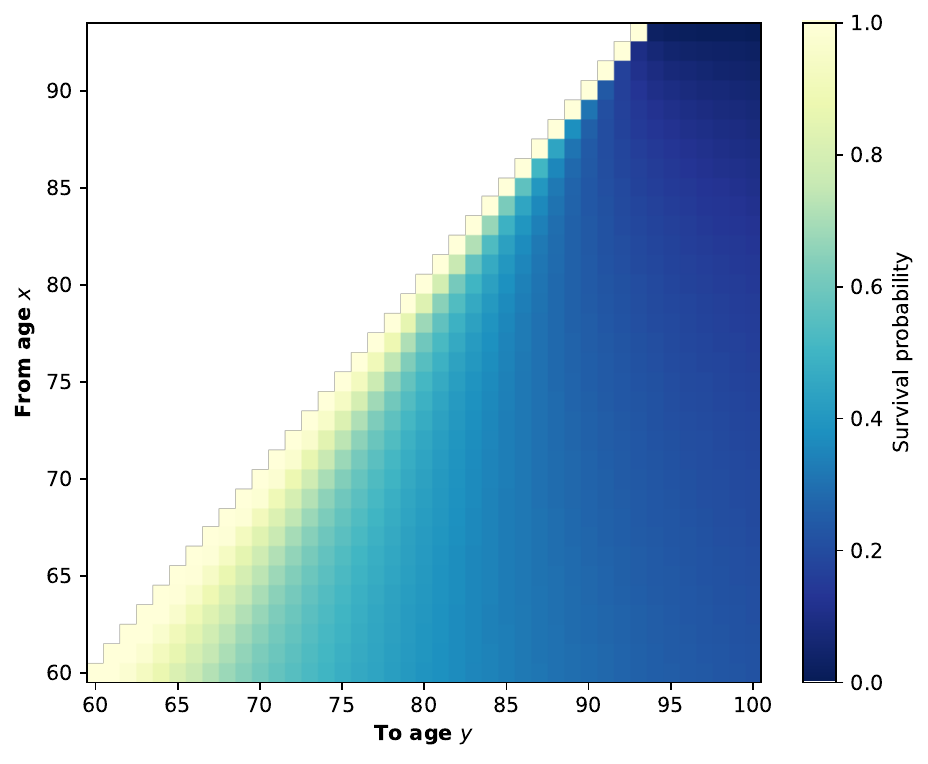}
    \caption{$\sigma_V = 0.30$}
\end{subfigure}
\caption{Illustrative restarted survival probability matrices under moderate and high mortality volatility, with each starting age $x$ assigned the vitality level $v_x=V_{60}-\delta(x-60)$ (positive restart states, $x\leq93$; Table~\ref{tab:combined_survival_reduced} reports $x\le90$).}
\label{fig:survival_heatmaps}
\end{figure}

\autoref{fig:survival_heatmaps} illustrates the survival probability matrix across ages $x$ and $y$ under moderate and high mortality volatility, $\sigma_V \in \{0.15, 0.30\}$. Each panel shows the illustrative restarted probability of surviving from age~$x$ to age~$y$, with lighter colors indicating higher survival likelihoods. Over the values shown, as $\sigma_V$ increases, survival probabilities decline at older ages, reflecting the amplified uncertainty in mortality dynamics. The diagonal dominance shows that survival remains highest along the age-consistent path, while off-diagonal entries capture cross-age transitions under stochastic vitality mortality risk.

\begin{figure}[h!]
\centering
\begin{subfigure}{0.48\textwidth}
    \centering
    \includegraphics[width=\textwidth, trim=0 180 0 120, clip]{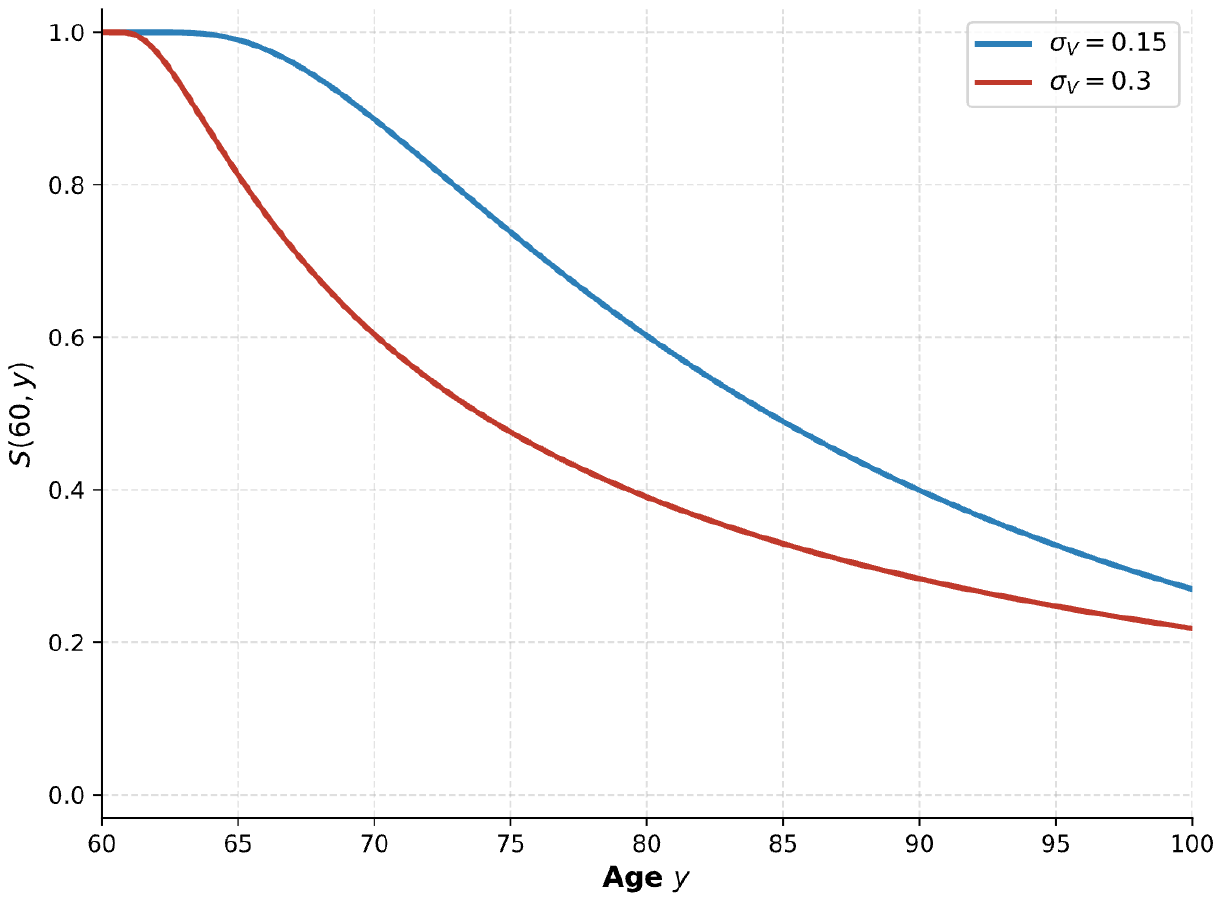}
    \caption{Survival from age $60$}
\end{subfigure}
\hfill
\begin{subfigure}{0.48\textwidth}
    \centering
    \includegraphics[width=\textwidth, trim=0 180 0 120, clip]{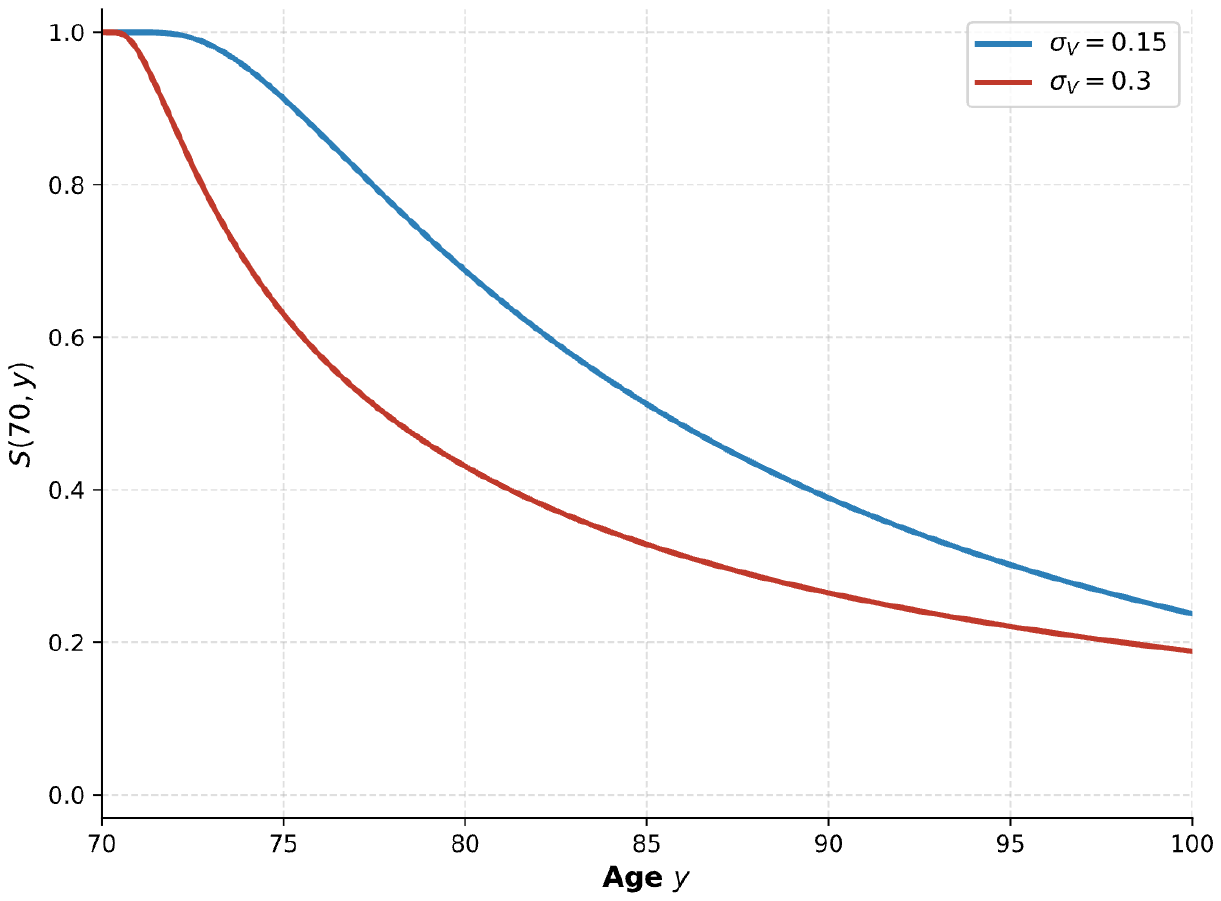}
    \caption{Survival from age $70$}
\end{subfigure}
\hfill
\begin{subfigure}{0.48\textwidth}
    \centering
    \includegraphics[width=\textwidth, trim=0 180 0 120, clip]{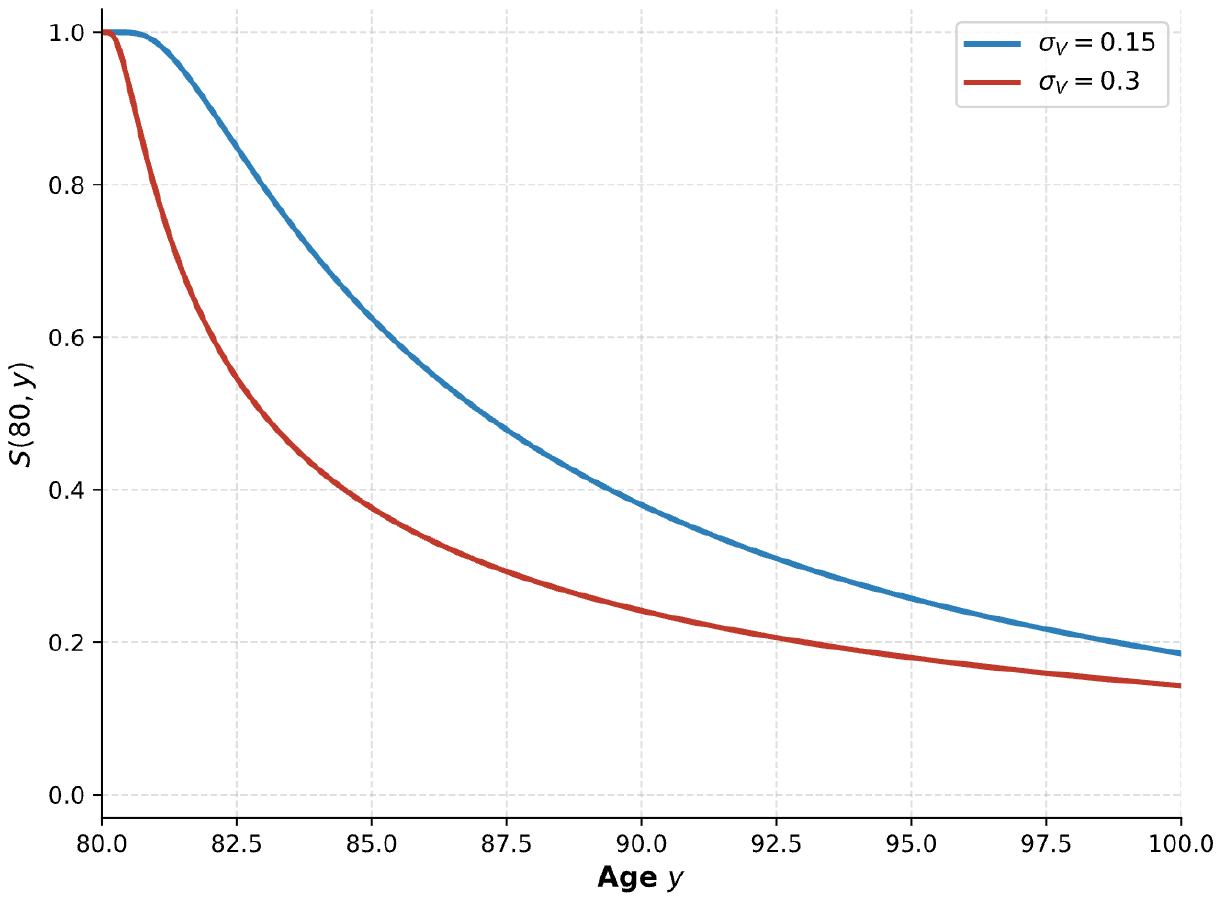}
    \caption{Survival from age $80$}
\end{subfigure}
\caption{Survival curves from ages $60$, $70$, and $80$ under moderate and high mortality volatility, $\sigma_V\in\{0.15,0.30\}$.}
\label{fig:survival_curves}
\end{figure}

\autoref{fig:survival_curves} compares survival probabilities from ages $x \in \{60, 70, 80\}$ to target ages $y$ under mortality volatility levels $\sigma_V \in \{0.15, 0.30\}$. Each curve starts from the corresponding positive vitality $v_x$. Each panel shows that survival probabilities decline with age, and over the two volatilities shown, higher $\sigma_V$ lowers survival likelihoods. The gap between the curves is largest at short horizons and narrows at advanced ages: from age $60$, the gap $S^{(0.15)}-S^{(0.30)}$ is $0.282$, $0.211$, $0.116$ and $0.052$ at ages $70$, $80$, $90$ and $100$. The curve for $\sigma_V=0.30$ has the steeper initial decline.

\subsection{Deterministic-vitality benchmark policies}
\noindent
We analyze the benchmark case in which vitality follows a deterministic decay path ($\sigma_V = 0$), so the agent faces no uncertainty about future health deterioration. The policies reported here are the deterministic-vitality benchmark policies of Theorem~\ref{thm:optimal_policies_deterministic}, obtained under the separable (frozen-$\chi$) approximation rather than from the full two-dimensional variational inequality.

\begin{figure}[h!]
\centering
\includegraphics[width=\textwidth]{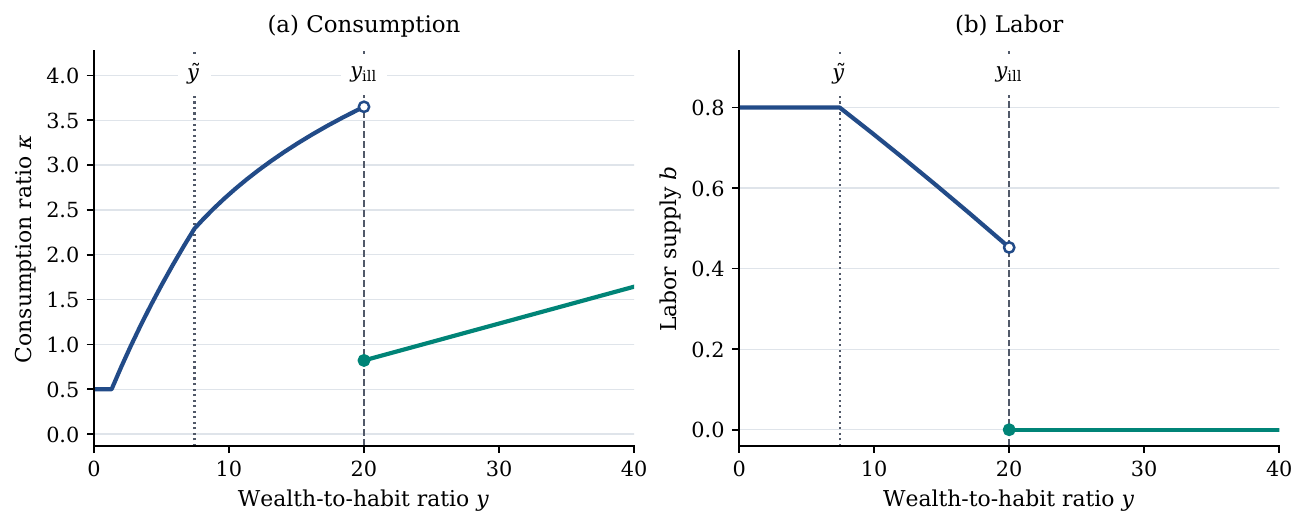}
\caption{Deterministic vitality ($\sigma_V=0$), with $v=1$, $\chi=1$, and imposed switch $y_{\mathrm{ill}}=20$. Labor leaves its cap at $\tilde y=7.448$.}
\label{fig:deterministic_vitality_combined}
\end{figure}

\autoref{fig:deterministic_vitality_combined}(a) shows the benchmark consumption-to-habit ratio $\kappa^{*(0)}(y)$ as a function of wealth-to-habit ratio $y$, at $v=1$, with $\chi=1$ and the imposed switch $y_{\mathrm{ill}}=20$. Open circles indicate continuation limits, while filled points at $y_{\mathrm{ill}}$ indicate conversion. For $\gamma>1$ and $\psi\le1$, as in the calibration, consumption is nondecreasing in wealth within each working region. It equals $\alpha$ when the floor binds; on the other branches, the bracket in \eqref{eq:kappa_star_deterministic} decreases in $y$ and its exponent is negative.

The consumption policy has three regions. At low wealth ($y<\tilde{y}^{(0)}(v)$), the labor constraint binds ($b^{*}=\bar b$), and consumption rises with wealth. Above $\tilde{y}^{(0)}(v)$, labor leaves its cap and becomes interior, changing the slope of the consumption schedule. At the imposed switch $y_{\mathrm{ill}}$, the policy changes to the linear annuity payout rule $\kappa(y)=k(v)y$. Consumption falls from $3.650$ to $0.822$.%

The benchmark labor supply $b^{*(0)}(y)$ in \autoref{fig:deterministic_vitality_combined}(b) has a three-region structure. For $y<\tilde{y}^{(0)}(v)=7.448$ the labor constraint binds and the agent supplies the maximum $b^{*}=\bar b$. In the region $\tilde{y}^{(0)}(v)\le y<y_{\mathrm{ill}}$, labor declines with wealth: by \eqref{eq:b_star_deterministic}, $1-b^{*}$ is increasing in $y$ for $\gamma>1$, so higher wealth raises leisure and the agent supplies less labor. At the imposed switch labor falls from $0.453$ to zero.

Under the deterministic vitality benchmark of Theorem~\ref{thm:optimal_policies_deterministic}, the risky portfolio share is the Merton fraction $p^{*(0)}(y)=\frac{\mu-r}{\gamma\sigma^2}=0.625,$ constant throughout the working region. This fraction follows from the relative curvature of the proxy in $y$,
$ -\frac{y\,\widehat H_{yy}(y,v)}{\widehat H_y(y,v)}=\gamma,$ which does not depend on vitality.

\subsubsection{Annuitization timing}
\noindent Setting $\sigma_V=0$ removes mortality risk but not financial risk: the risky position $p^{*(0)}y$ is positive, so wealth remains a diffusion driven by $W^S$. The illustrative annuitization time is the first hitting time of the imposed switch, $\tau_a^{\mathrm{ill}}=\inf\{0\le t<\tau_d: y_t\ge \max(y_{\mathrm{ill}},\alpha\,\ddot a_r(V_t))\}$, where $y_{\mathrm{ill}}$ is the prescribed threshold of Definition~\ref{def:y_star_vitality}, not a free boundary of the full non-separable problem. A prescribed threshold must also satisfy the feasibility condition \eqref{eq:annuity_feasible}. For $y_{\mathrm{ill}}=20$ and $\alpha=0.5$, $20\ge\alpha\,\ddot a_r(v)$ holds if and only if $v\le-\ln(1-20r/\alpha)/q_r$, that is $v\le2.41$ for $\sigma_V=0$, and $v\le2.48$, $3.22$ and $5.41$ for $\sigma_V=0.05$, $0.20$ and $0.50$; at $V_0=1$ the bound is met in every case. The agent converts wealth into an annuity paying $k(v)\,y_{\tau_a}$, where the payout rate $k(v)>r$ reflects the mortality credit at the current vitality level. Because vitality evolves deterministically, the agent faces no longevity risk once the threshold is reached. The threshold is imposed, so the timing is determined by the first time the wealth path reaches $y_{\mathrm{ill}}$.

In the deterministic case, consumption rises with wealth in the working regions and falls at the imposed switch, labor supply is maximal at low wealth and falls as wealth increases, and conversion takes place at $y_{\mathrm{ill}}$. The payout $k(v)$ and the feasibility bound $\alpha\,\ddot a_r(v)$ vary with vitality, while $y_{\mathrm{ill}}$ is held fixed. The next section examines how these policies change when vitality is stochastic.
\begin{figure}[h!]
\centering
\includegraphics[width=0.6\textwidth]{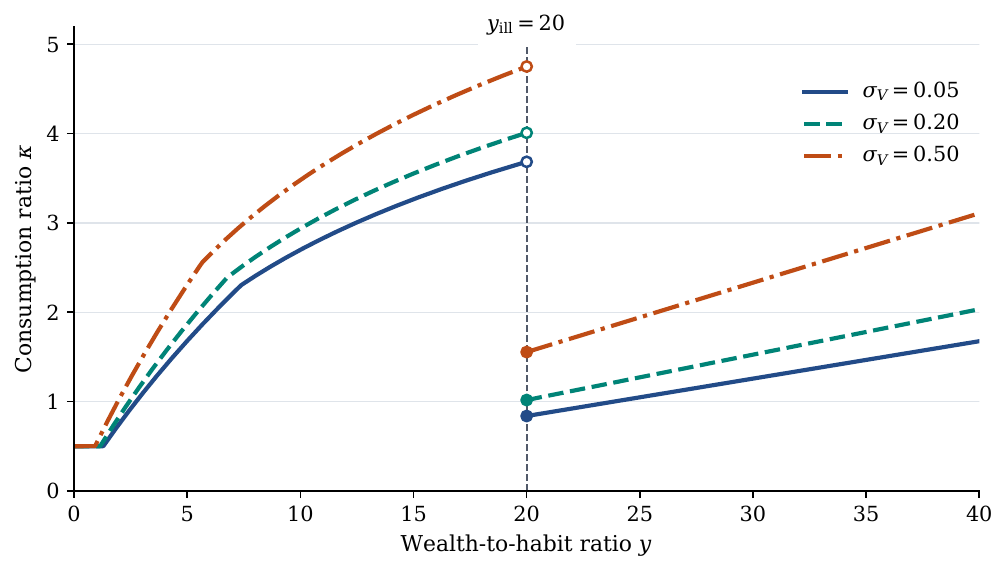}
\caption{Benchmark consumption against the wealth-to-habit ratio $y$ for different vitality volatilities at $v=1$, with $\chi=1$, prescribed annuitization threshold $y_{\mathrm{ill}}=20$ and fair payout $k(v)=1/\ddot a_r(v)$ for each $\sigma_V$.}
\label{fig:stoch_cons}
\end{figure}

\begin{figure}[h!]
\centering
\includegraphics[width=0.6\textwidth]{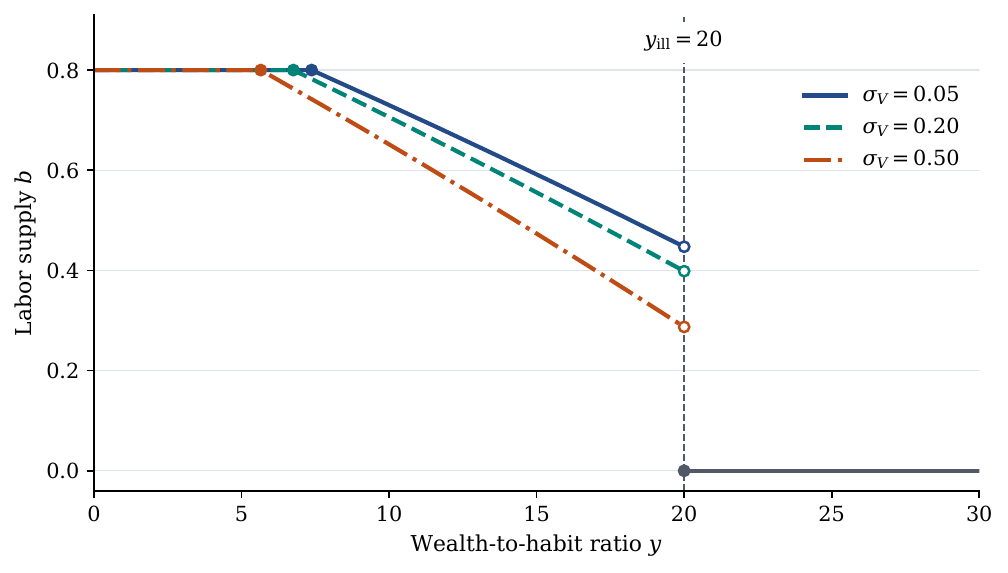}
\caption{Benchmark labor supply under the parameters of \autoref{fig:stoch_cons}. Higher volatility reduces labor on the interior branch.}
\label{fig:stoch_labor}
\end{figure}

\begin{figure}[h!]
    \centering
    \includegraphics[width=0.75\textwidth]{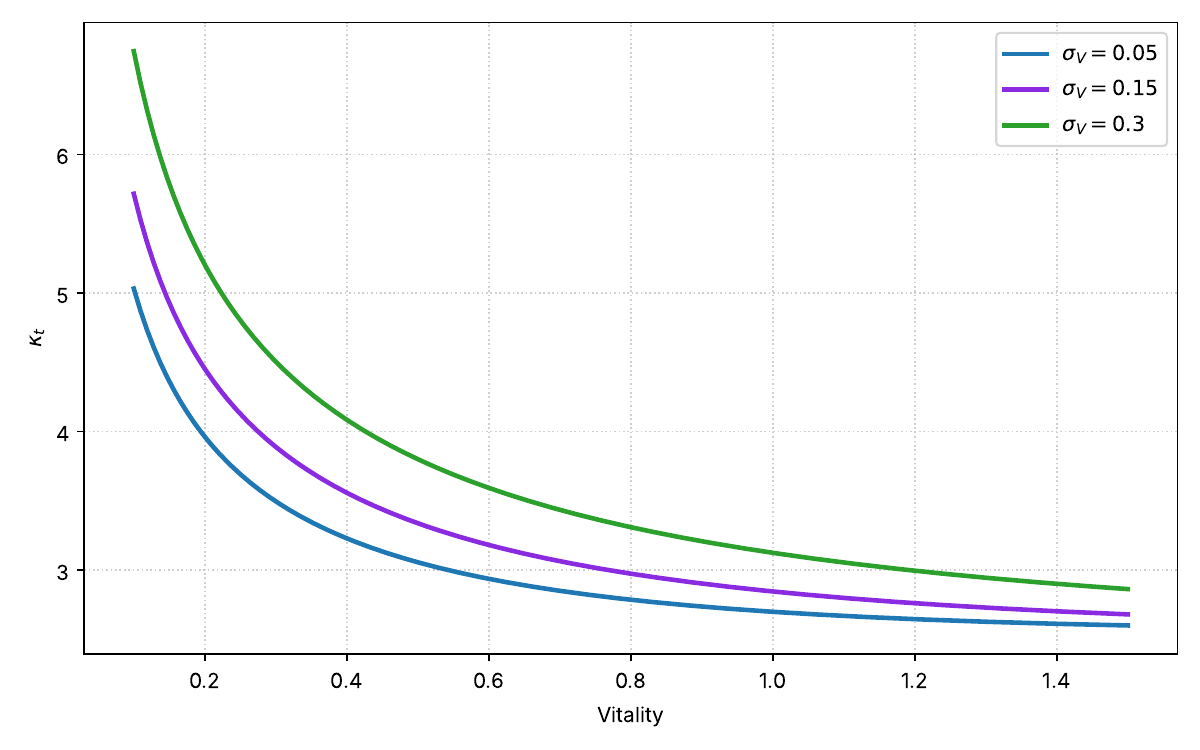}
    \caption{Sensitivity of benchmark consumption to vitality volatility
    $\sigma_V \in \{0.05,\,0.15,\,0.30\}$, at $y=10$ with $\chi=1$, for $v\in[0.1,1.5]$.}
    \label{fig:sensitivity_kappa}
\end{figure}

\subsection{Stochastic-vitality benchmark policies}\label{Stochastic_Vitality}
\noindent This section presents the benchmark policies of Corollary~\ref{cor:optimal_policies_stochastic} when vitality is stochastic, again under the separable (frozen-$\chi$) approximation. We compare the policy functions for three vitality volatility levels, $\sigma_V \in \{0.05,\,0.20,\,0.50\}$.

Under the frozen-$\chi$ multiplier, $f=\chi\,\ddot a_\Lambda$ with $\ddot a_\Lambda(v)=(1-e^{-q_\Lambda v})/\Lambda$ (Appendix~\ref{app:annuity_vitality}). Since $q_\Lambda=2\Lambda/(\delta+\sqrt{\delta^2+2\sigma_V^2\Lambda})$ decreases with $\sigma_V$, $f$ decreases with $\sigma_V$ at every $v>0$, and it increases with $v$. In the interior region, \eqref{eq:kappa_star_deterministic} and \eqref{eq:b_star_deterministic} raise $f$ to the negative power $1/(\psi(1-\gamma)-\gamma)$. Hence, at fixed $(y,v)$ and fixed $\chi$, when both controls are interior on the working branch, higher $\sigma_V$ raises consumption and leisure and lowers labor, and higher $v$ lowers consumption and raises labor; in the cap region the same holds for consumption, since there $\kappa^*=[f y^{-\gamma}(1+\tilde\rho y)/(1-\bar b)^{\psi(1-\gamma)}]^{-1/\gamma}$.

\autoref{fig:stoch_cons} shows the benchmark consumption rate $\kappa^{*(\sigma_V)}(y)$ at $v=1$, computed as the joint maximizer of the Hamiltonian over $\kappa\ge\alpha$ and $b\in[0,\bar b]$ with $\chi=1$. The annuitization threshold is the prescribed value $y_{\mathrm{ill}}=20$, held fixed across the three volatility levels; the labor-constraint threshold is computed, $\tilde y^{(\sigma_V)}=7.38$, $6.76$ and $5.65$ for $\sigma_V=0.05$, $0.20$ and $0.50$. At very low wealth the consumption floor binds, and there the three consumption curves coincide at $\kappa=\alpha$. Elsewhere in the working region, consumption is higher at higher $\sigma_V$. After annuitization $\kappa=k(v)\,y$ with the fair rate $k(v)=1/\ddot a_r(v)$ of \eqref{eq:fair_payout}, which also depends on $\sigma_V$: at $v=1$, $k=0.042$, $0.051$ and $0.078$. The post-annuitization consumption schedules vary with $\sigma_V$ because the annuity payout rate $k(v)$ varies across scenarios. At
$y_{\mathrm{ill}}=20$, consumption drops upon annuitization: annuity income $k(v)y_{\mathrm{ill}}$ is below pre-annuitization consumption, which includes income from labor. The drop reflects the prescribed annuitization
threshold.

Figure~\ref{fig:stoch_labor} shows the labor supply $b^{*(\sigma_V)}(y)$ at $v=1$, computed by joint constrained maximization with $\chi=1$: labor is at its upper bound $\bar b$ at low wealth, leaves the cap at $\tilde y^{(\sigma_V)}$, declines with wealth in the interior region, and falls to zero at the imposed switch $y_{\mathrm{ill}}=20$. Higher volatility reduces labor on the interior branch. Under the frozen-$\chi$ multiplier, higher vitality volatility shortens the effective horizon $\ddot a_\Lambda$ and reduces the marginal value of wealth, $\widehat H_y=f y^{-\gamma}$. This increases the relative value of leisure and reduces labor supply at a given $(y,v)$. Labor can also reach zero before conversion. At $v=0.1$ and $\sigma_V=0.20$, the unconstrained labor rule reaches zero at $y=16.266$ and then becomes negative, and at $y=19$ the constrained maximizer has $b=0$.

\subsection{Sensitivity of benchmark consumption to vitality volatility}
\noindent \autoref{fig:sensitivity_kappa} plots the benchmark consumption rate $\kappa^{*(\sigma_V)}(v)$ against vitality $v$ and volatility $\sigma_V$ at $y=10$ and $\chi=1$. At each point, consumption and labor are chosen jointly to maximize the Hamiltonian over $\kappa\geq\alpha$ and $b\in[0,\bar b]$. Neither the consumption floor nor the labor bounds bind over the plotted range. Consumption falls as vitality increases. Higher vitality lengthens expected remaining lifetime and raises $f=\chi\,\ddot a_\Lambda$, increasing the marginal value of wealth and reducing the consumption rate. By contrast, consumption rises with volatility. At $v=0.1$, it increases from $5.03$ at $\sigma_V=0.05$ to $5.72$ and $6.74$ at $\sigma_V=0.15$ and $0.30$, respectively. At $v=1.5$, the corresponding values are $2.60$, $2.68$, and $2.86$. Higher volatility reduces $\ddot a_\Lambda$, lowering the value of the remaining lifetime and increasing consumption. The differences between volatility levels are larger at low vitality and narrow as vitality increases. These comparative statics follow from the frozen-$\chi$ formula: $\partial f/\partial v>0$, $\partial f/\partial\sigma_V<0$, and consumption decreases with $f$. They apply to this benchmark, rather than to the full non-separable problem. We restrict the plot to $v\geq0.1$, since $f(v)\to0$ as $v\to0$ and the consumption rate has no finite limit at zero vitality.

\subsection{A lower bound for immediate annuitization}\label{sec:lower_bound_numerics}
\noindent
Proposition~\ref{prop:lower_bound_annuitization} holds in the full model and does not use the frozen-$\chi$ proxy. At the calibration, $b_0=1/(1+\psi)=2/3$ lies in $[\alpha/w,\bar b]=[0.05,0.8]$, so $\kappa_0=wb_0=20/3$ and the composite consumption is $m=20/(3\sqrt3)\approx3.849$. Table~\ref{tab:lower_bound} reports the bound $m\,\ddot a_r(1)$ at $v=1$ and the utility difference $J_{\mathrm{work}}-G(20,1)$. Here $J_{\mathrm{work}}=m^{1-\gamma}\ddot a_\beta(1)/(1-\gamma)$ is the payoff of working at $b_0$, consuming the wage and never buying the annuity. The table also reports the labor quantities of Figures~\ref{fig:deterministic_vitality_combined} and~\ref{fig:stoch_labor} and the post-conversion consumption $20\,k(1)$.

\begin{table}[h!]
\centering
\caption{Benchmark labor at $v=1$ with $\chi=1$ and $y_{\mathrm{ill}}=20$, and the lower bound of Proposition~\ref{prop:lower_bound_annuitization} with $b_0=2/3$.}
\label{tab:lower_bound}
\renewcommand{\arraystretch}{1.15}
\small
\begin{tabular}{rrrrrrr}
\toprule
$\sigma_V$ & $\tilde y$ & $b(10)$ & $b(20^-)$ & $20\,k(1)$ & $m\,\ddot a_r(1)$ & $J_{\mathrm{work}}-G(20,1)$\\
\midrule
0     & 7.4484 & 0.7326 & 0.4525 & 0.8221 & 93.64 & 20.1573\\
0.05  & 7.3762 & 0.7301 & 0.4473 & 0.8377 & 91.89 & 19.2285\\
0.20  & 6.7582 & 0.7063 & 0.3986 & 1.0166 & 75.72 & 11.9796\\
0.50  & 5.6545 & 0.6519 & 0.2873 & 1.5539 & 49.54 & 4.0819\\
\bottomrule
\end{tabular}
\end{table}

For the four volatility levels the bound lies between $49.54$ and $93.64$, well above the imposed switch $y_{\mathrm{ill}}=20$, and the utility difference is positive in every case. At $v=1$, immediate annuitization at $y=20$ is strictly suboptimal in the full model. The switch at $y_{\mathrm{ill}}=20$ in Figures~\ref{fig:deterministic_vitality_combined}-\ref{fig:stoch_labor} illustrates the policies before and after conversion rather than the optimal timing of annuitization. At this point, the proxy also differs from the value assigned at conversion. At $v=1$ and $\sigma_V=0.20$, the left limit of the proxy at $y=20$ is $-0.535$, while $G(20,1)=-16.279$.

Labor income provides an alternative to annuitization. An agent who works at \(b_0\) and consumes the wage maintains composite consumption at \(m\) without drawing on wealth, whereas an agent who annuitizes gives up labor income. Consequently, a necessary condition for immediate annuitization to be optimal is that the annuity provide a consumption-to-habit ratio of at least \(m\), that is,
\[
y\geq m\ddot a_r(v).
\]
This lower bound decreases with vitality volatility and increases with the current level of vitality. At \(v=1\), it decreases from $93.64$ at \(\sigma_V=0\) to $49.54$ at \(\sigma_V=0.50\). These comparative statics describe how the region in which immediate annuitization can be ruled out by Proposition~\ref{prop:lower_bound_annuitization} varies with the mortality parameters. They do not establish the corresponding comparative statics of the optimal annuitization boundary. The result relies on the proportional wage specification in Assumption~\ref{ass:constant_wage_vit} and the availability of labor at all positive vitality levels before annuitization.

\section{Conclusion}\label{Conclusion_Recommendations_vitality}
\noindent This paper develops a lifecycle framework in which consumption, labor supply, retirement, and annuitization decisions are jointly determined under a vitality-based mortality process. Modeling longevity as the first-passage time of a latent health reserve incorporates stochastic health dynamics into economic decision-making, allowing survival uncertainty to interact with wealth and labor choices in a unified framework. We formulate the resulting problem as a two-dimensional variational inequality. Freezing the flow term in the reduced Hamilton-Jacobi-Bellman equation yields a closed-form continuation proxy with explicit consumption, labor, and portfolio rules. The frozen-\(\chi\) multiplier does not satisfy the smooth-fit condition at the annuity obstacle. Consequently, the proxy cannot identify the annuitization boundary, and the numerical illustrations instead use a fixed, feasible annuitization threshold.

On the interior working branch, higher vitality volatility raises consumption and leisure and lowers labor supply at given wealth and vitality. Over the range in Figure~\ref{fig:sensitivity_kappa}, the consumption effect is largest at low vitality. Under the separable benchmark, the portfolio share remains the constant Merton fraction. Thus, vitality risk affects consumption and labor decisions over time, but not the portfolio allocation. In the full model, a feasible strategy financed by labor income gives a lower bound on the wealth required for immediate annuitization to be optimal; at the calibration this bound lies well above the imposed threshold. The payout and feasibility vary with vitality. The location of an optimal stopping boundary remains undetermined, and fully optimized, volatility-dependent annuitization policies would require solving the full two-dimensional variational inequality, which is beyond the scope of this paper.
Future work could allow for jumps or regime shifts in vitality to capture catastrophic health events; incorporating learning would link subjective and objective survival beliefs; and health-contingent annuity pricing would connect vitality risk to insurance market design. %

Overall, the vitality-based approach offers a flexible and biologically grounded framework for modeling retirement behavior under personalized longevity risk. By integrating stochastic health dynamics with lifecycle financial decision-making, the framework enables a more individualized assessment of how health trajectories and survival uncertainty shape retirement timing, annuity demand, late-life labor supply, and the broader economic implications of health risk.

\section*{CRediT Authorship Contribution Statement}
\noindent \textbf{Criscent Birungi}: Conceptualization, Methodology, Formal analysis, Investigation, Writing - original draft, Writing - review \& editing. 
\textbf{Cody Hyndman}: Conceptualization, Methodology, Formal analysis, Review \& editing. \\

\noindent {\bf Declaration of generative AI use}: During the preparation of this manuscript, the authors used generative AI tools to assist with mathematical review, the development of the comparison argument in Proposition~\ref{prop:lower_bound_annuitization}, numerical checks and revisions to the exposition. Several versions of these tools were used over the course of the research. The authors independently verified the mathematical arguments and numerical results and take full responsibility for the content of the manuscript.
\\

\noindent {\bf Declaration of competing interest}:  The authors declare no competing interests.

\bibliographystyle{plainnat}
\bibliography{Vitality_references.bib}

\appendix
\section{Appendix: Proofs and Derivations}
\numberwithin{equation}{subsection}

\subsection{Annuity pricing under the vitality framework}
\label{app:annuity_vitality}
\noindent
At the annuitization time $\tau_a$ the agent converts wealth $X_{\tau_a}$ into a life annuity paying a continuous stream $k(v)X_{\tau_a}$ until death, where $V_{\tau_a}=v$. By \eqref{eq:vitality_SDE} the residual lifetime $\tau_d-\tau_a$ is the first passage to zero of
\begin{equation}\label{eq:vitality_from_tau}
  V_{\tau_a+s}=v-\delta s-\sigma_V\bigl(W^{V}_{\tau_a+s}-W^{V}_{\tau_a}\bigr),
  \qquad s\ge0 .
\end{equation}
For a Brownian motion with constant drift, the reflection principle gives
\begin{equation}\label{eq:survival_vitality}
{}_{s}p(v)=\mathbb{P}_v(\tau_d>s)
=\Phi\!\left(\frac{v-\delta s}{\sigma_V\sqrt{s}}\right)
 -e^{\,2\delta v/\sigma_V^{2}}\,
  \Phi\!\left(-\frac{v+\delta s}{\sigma_V\sqrt{s}}\right),
\end{equation}
with $\Phi$ the standard normal distribution function; this is the survival curve appearing in \eqref{eq:annuity_factors}. Actuarial fairness in a competitive insurance market prices the stream at $r$ under the objective probabilities \eqref{eq:survival_vitality}, giving \eqref{eq:fair_payout} and hence $g(v)=\ddot a_r(v)^{\gamma-1}\ddot a_\beta(v)$ as in \eqref{eq:G_reduced}. Neither the pricing discount rate nor the survival curve involves $\beta$; the subjective rate enters only through $\ddot a_\beta$ in the agent's valuation of the purchased stream.

The annuity factors have a closed form. Write $T_v:=\tau_d-\tau_a$ for the residual lifetime. By Fubini's theorem, $\ddot a_\lambda(v)=\int_0^\infty e^{-\lambda s}\mathbb P(T_v>s)\,ds=\bigl(1-\mathbb E[e^{-\lambda T_v}]\bigr)/\lambda$. For the first passage to zero of a Brownian motion with drift $-\delta$ and volatility $\sigma_V$ started at $v$, $\mathbb E[e^{-\lambda T_v}]=e^{-q_\lambda v}$, where $q_\lambda>0$ is the positive root of $\tfrac12\sigma_V^2q^2+\delta q-\lambda=0$. Hence
\begin{equation}\label{eq:annuity_closed_form}
  \ddot a_\lambda(v)=\frac{1-e^{-q_\lambda v}}{\lambda},
  \qquad
  q_\lambda=\frac{\sqrt{\delta^2+2\sigma_V^2\lambda}-\delta}{\sigma_V^2}
  =\frac{2\lambda}{\delta+\sqrt{\delta^2+2\sigma_V^2\lambda}} .
\end{equation}
In the deterministic limit $\sigma_V\to0$, $q_\lambda\to\lambda/\delta$, ${}_{s}p(v)=\mathbf{1}\{s<v/\delta\}$ and
\begin{equation}\label{eq:annuity_deterministic}
  \ddot a_\lambda(v)=\frac{1-e^{-\lambda v/\delta}}{\lambda},
  \qquad
  g(v)=\left(\frac{1-e^{-rv/\delta}}{r}\right)^{\gamma-1}
       \frac{1-e^{-\beta v/\delta}}{\beta}.
\end{equation}
Because $\ddot a_r$ and $\ddot a_\beta$ depend on $v$, the post-annuitization value $G$ is vitality-dependent through $g$ alone. If the continuation value is separable, Lemma~\ref{lem:candidate_separable}(iii) gives the exercise set $\mathcal{S}$ in \eqref{eq:exercise_set}, whose only $y$-dependence is the feasibility constraint \eqref{eq:annuity_feasible}. Any further dependence of the stopping decision on wealth comes from the non-homothetic terms discussed in Remark~\ref{rem:separability_scope}.

\subsection{Separable structure and reduced HJB in vitality}
\label{appendix:proof_prop:separable_vitality}
\begin{proof}[Proof of Lemma~\ref{lem:candidate_separable} and
Proposition~\ref{prop:benchmark_reduction}]
Consider the homothetic candidate
\begin{equation}
  H(y,v)=\frac{y^{1-\gamma}}{1-\gamma}\,f(v),
  \label{eq:ansatz_H_proof}
\end{equation}
with derivatives
\begin{align}
  H_y &= y^{-\gamma}f(v), &
  H_{yy} &= -\gamma\,y^{-\gamma-1}f(v), \label{eq:Hy_proof}\\
  H_v &= \frac{y^{1-\gamma}}{1-\gamma}f'(v), &
  H_{vv} &= \frac{y^{1-\gamma}}{1-\gamma}f''(v). \label{eq:HvHvv_proof}
\end{align}
The portfolio first-order condition uses only $H_y$ and $H_{yy}$:
\begin{equation}\label{eq:merton_appendix}
p^{\star}=-\frac{\mu-r}{\sigma^{2}}\frac{H_y}{y\,H_{yy}}
=-\frac{\mu-r}{\sigma^{2}}\cdot
  \frac{y^{-\gamma}f(v)}{y\bigl(-\gamma y^{-\gamma-1}f(v)\bigr)}
=\frac{\mu-r}{\gamma\sigma^{2}},
\end{equation}
so $f$ cancels, proving part (i). For part (ii), write $\ell=1-b$ and $U=-\frac{1}{\gamma-1}\exp\bigl((1-\gamma)\ln\kappa+\psi(1-\gamma)\ln\ell\bigr)$. For $\gamma>1$ the exponent is strictly convex in $(\kappa,\ell)$, so $U$ is strictly concave, and $U(\kappa,b)-H_y(1+\tilde\rho y)\kappa+wH_yb$ is strictly concave on $[\alpha,\infty)\times[0,\bar b]$. It tends to $-\infty$ as $\kappa\to\infty$, so it has a unique maximizer, characterized by the Karush-Kuhn-Tucker conditions \eqref{eq:foc_kappa_vit}-\eqref{eq:foc_b_vit}. The interior case is derived in \eqref{eq:foc_kappa_det_appendix}-\eqref{eq:mrs_appendix} below; when $\kappa=\alpha$, \eqref{eq:foc_b_vit} with $U_b=-\psi\alpha^{1-\gamma}\ell^{\psi(1-\gamma)-1}$ gives the floor labor rule of Lemma~\ref{lem:candidate_separable}(ii). For part (iii), \eqref{eq:obstacle_factored} is immediate from \eqref{eq:G_reduced}. Immediate exercise is available on the feasible set \eqref{eq:annuity_feasible}, so $H\ge G$ there, which gives $f\le g$ for $\gamma>1$ and the exercise set \eqref{eq:exercise_set}.

For the reduction, substitute \eqref{eq:Hy_proof}-\eqref{eq:HvHvv_proof} into the continuation branch of \eqref{eq:HJB_vitality_clean}, using the generator \eqref{eq:generator_vitality} with
$U(\kappa,b)=\frac{1}{1-\gamma}\bigl(\kappa(1-b)^{\psi}\bigr)^{1-\gamma}$
and divide by $y^{1-\gamma}>0$:
\begin{align}
0=\sup_{p,\;\kappa\ge\alpha,\;0\le b\le\bar b}\Bigg\{ &
\frac{1}{1-\gamma}\,\frac{\bigl(\kappa(1-b)^{\psi}\bigr)^{1-\gamma}}{y^{1-\gamma}}
-\frac{\beta}{1-\gamma}f(v)
+f(v)\Bigl[(r+\tilde\rho)+p(\mu-r)
   -\kappa\Bigl(\tfrac1y+\tilde\rho\Bigr)+\tfrac{wb}{y}\Bigr]
\nonumber\\
&-\frac{\delta}{1-\gamma}f'(v)
-\tfrac12\gamma f(v)\sigma^{2}p^{2}
+\frac{\sigma_V^{2}}{2(1-\gamma)}f''(v)
\Bigg\}.
\label{eq:HJB_reduced_proof}
\end{align}
Three terms in \eqref{eq:HJB_reduced_proof} depend explicitly on $y$: $\kappa^{1-\gamma}y^{\gamma-1}$, $\kappa/y$ and $wb/y$. The ansatz \eqref{eq:ansatz_H_proof} alone therefore does not decouple the state space; a reduction to an equation in $v$ holds only where these non-homothetic terms cancel, as detailed in Remark~\ref{rem:separability_scope}.

In the homothetic benchmark of Proposition~\ref{prop:benchmark_reduction}, setting $\tilde\rho=0$, $b\equiv0$ and taking the floor slack gives $(1-b)^{\psi}=1$, so the consumption first-order condition reduces to $\kappa^{-\gamma}=f(v)y^{-\gamma}$ and
\begin{equation}\label{eq:kappa_benchmark}
  \kappa^{\star}=y\,f(v)^{-1/\gamma},
\end{equation}
while the portfolio block evaluates at \eqref{eq:merton_appendix} to
\begin{equation}\label{eq:portfolio_block}
  p^{\star}(\mu-r)-\tfrac12\gamma\sigma^{2}(p^{\star})^{2}
  =\frac{(\mu-r)^{2}}{2\gamma\sigma^{2}}=:\theta .
\end{equation}
Multiplying \eqref{eq:HJB_reduced_proof} by $(1-\gamma)$ and substituting \eqref{eq:kappa_benchmark}-\eqref{eq:portfolio_block}, the utility term becomes $\bigl(yf^{-1/\gamma}\bigr)^{1-\gamma}y^{\gamma-1}=f^{1-1/\gamma}$ and the consumption drift term becomes $-(1-\gamma)f\cdot f^{-1/\gamma}=-(1-\gamma)f^{1-1/\gamma}$, so the two combine to $\gamma f^{1-1/\gamma}$. Collecting,
\begin{equation}\label{eq:reduced_ODE_derived}
  \tfrac12\sigma_V^{2}f''(v)-\delta f'(v)
  -\underbrace{\bigl[\beta-(1-\gamma)(r+\theta)\bigr]}_{=\,\Lambda}f(v)
  +\gamma f(v)^{1-1/\gamma}=0,
\end{equation}
the continuation branch of \eqref{eq:reduced_ODE}. Multiplication by $(1-\gamma)$ is multiplication by a negative number when $\gamma>1$, which is what reverses the sense of the obstacle in \eqref{eq:reduced_ODE} to a $\min$; on the continuation region, where the first argument of the $\min$ vanishes, this is the equality stated here. The bracket is independent of $y$. The reduction is therefore conditional: it holds when $H$ has the separable form \eqref{eq:ansatz_H_proof} in the homothetic setting. Slackness of the constraints in a region does not by itself establish that $H$ is homogeneous in $y$.
\end{proof}

\subsection{Deterministic-vitality benchmark policies}
\label{appendix:proof_optimal_policies_vitality}
\begin{proof}[Proof of Theorem~\ref{thm:optimal_policies_deterministic}]
Under deterministic mortality ($\sigma_V=0$) vitality follows
$\dot V_t=-\delta$, so the remaining lifetime is $t^{*}=v/\delta$. Setting $\sigma_V=0$ eliminates the second-order vitality term, and on the
continuation region the deterministic HJB is
\begin{equation}
\beta H=\sup_{p,\;\kappa\ge\alpha,\;0\le b\le\bar b}\Bigl\{
U(\kappa,b)+H_y\bigl[(r+\tilde\rho)y+py(\mu-r)-\kappa(1+\tilde\rho y)+wb\bigr]
-\delta H_v+\tfrac12 H_{yy}\sigma^{2}p^{2}y^{2}\Bigr\},
\label{eq:HJB_det_appendix}
\end{equation}
which under \eqref{eq:ansatz_H_proof} is \eqref{eq:HJB_reduced_proof}
without the $f''$ term. The multiplier itself is not linear in $v$: in fact $(f^{(0)}_j)''(v)=-\chi_j\Lambda e^{-\Lambda v/\delta}/\delta^{2}$. 
The maximization over $(p,\kappa,b)$ does not involve $f'$.
For fixed $v$, the controls enter the Hamiltonian in the same way as
in the frozen-hazard benchmark of \citet{birungi2026habit}. The $p$-dependent part is
$f(v)\bigl[p(\mu-r)-\tfrac12\gamma\sigma^{2}p^{2}\bigr]$, maximized at
\begin{equation}
p^{*(0)}=\frac{\mu-r}{\gamma\sigma^{2}} .
\label{eq:p_star_det_appendix}
\end{equation}
When $\kappa>\alpha$ and $0<b<\bar b$, the first-order conditions for $\kappa$ and $b$ are
\begin{align}
\kappa^{-\gamma}(1-b)^{\psi(1-\gamma)}
  &= f^{(0)}(v)\,y^{-\gamma}(1+\tilde\rho y),
  \label{eq:foc_kappa_det_appendix}\\
\psi\,\kappa^{1-\gamma}(1-b)^{\psi(1-\gamma)-1}
  &= w\,f^{(0)}(v)\,y^{-\gamma},
  \label{eq:foc_b_det_appendix}
\end{align}
which are the interior case of part (ii) of Lemma~\ref{lem:candidate_separable}. Dividing
\eqref{eq:foc_kappa_det_appendix} by \eqref{eq:foc_b_det_appendix}
eliminates $f^{(0)}$ and $y^{-\gamma}$ and gives the intratemporal
condition \eqref{eq:mrs},
\begin{equation}\label{eq:mrs_appendix}
  1-b^{\star}=\frac{\psi(1+\tilde\rho y)}{w}\,\kappa^{\star}
  \;=:\;B(y)\,\kappa^{\star}.
\end{equation}
Substituting \eqref{eq:mrs_appendix} into \eqref{eq:foc_kappa_det_appendix} gives $\kappa^{\psi(1-\gamma)-\gamma}=\Xi(y)\,B(y)^{-\psi(1-\gamma)}$ with $\Xi(y):=f^{(0)}(v)y^{-\gamma}(1+\tilde\rho y)$, hence
\begin{equation}\label{eq:kappa_star_appendix}
  \kappa^{\star}
  =\left[f^{(0)}(v)\,y^{-\gamma}\,(1+\tilde\rho y)^{\,1-\psi(1-\gamma)}
         \Bigl(\tfrac{w}{\psi}\Bigr)^{\psi(1-\gamma)}
   \right]^{\frac{1}{\psi(1-\gamma)-\gamma}} ,
\end{equation}
the interior branch of \eqref{eq:kappa_star_deterministic}, and substituting \eqref{eq:kappa_star_appendix} back into \eqref{eq:mrs_appendix},
\begin{equation}\label{eq:b_star_appendix}
  1-b^{\star}
  =\left[\frac{w^{\gamma}\,f^{(0)}(v)\,y^{-\gamma}\,(1+\tilde\rho y)^{\,1-\gamma}}{\psi^{\gamma}}
   \right]^{\frac{1}{\psi(1-\gamma)-\gamma}} ,
\end{equation}
which gives the interior branch of \eqref{eq:b_star_deterministic}. Letting $\psi\downarrow0$ in \eqref{eq:kappa_star_appendix}, with $(w/\psi)^{\psi(1-\gamma)}\to1$, gives $\kappa^{\star}=[f^{(0)}y^{-\gamma}(1+\tilde\rho y)]^{-1/\gamma}$, the pure-consumption rule.

For $\gamma>1$ the bracket in \eqref{eq:b_star_appendix} is strictly decreasing in $y$, since both $y^{-\gamma}$ and $(1+\tilde\rho y)^{1-\gamma}$ are, and by the restriction $\psi(1-\gamma)-\gamma<0$ of \eqref{eq:param_restrictions} its exponent is negative. Hence $1-b^{\star}$ is increasing in $y$, so labor supply falls as wealth rises; moreover, as $y\downarrow0$ the right-hand side of \eqref{eq:b_star_appendix}, $1-b^{\star}$, tends to zero, so unconstrained labor $b^{\star}$ tends to one and the upper bound necessarily binds at low wealth. 
When the consumption floor binds, \eqref{eq:foc_b_vit}  gives $1-b^\star$ proportional to $y^{\gamma/[1+\psi(\gamma-1)]}$ before imposing the labor bounds. 
 The two leisure formulas coincide at a transition
between binding and slack consumption floors when
labor is interior, and agree after projection onto
$[1-\bar b,1]$ when a labor bound binds. 
For $0<y<Y_{\rm ill}(v)$ and $y\leq\tilde y^{(0)}(v)$, labor equals $\bar b$ and consumption is given by the capped-labor expression in (2.47). For $\tilde y^{(0)}(v)<y<Y_{\rm ill}(v)$, labor is below the cap and \eqref{eq:kappa_star_appendix}-\eqref{eq:b_star_appendix} apply whenever $\kappa^\star>\alpha$ and $b^\star>0$.

Let $\kappa_{\mathrm{FOC}}^{*(0)}$ denote the consumption component of the joint maximizer with the consumption floor removed and both labor bounds retained.
If $\kappa_{\mathrm{FOC}}^{*(0)}>\alpha$ and \eqref{eq:b_star_appendix}
gives $b^\star\leq 0$, then $b^{*(0)}=0$ and
$\kappa^{*(0)}$ follows from \eqref{eq:foc_kappa_det_appendix}  at $b=0$.
If $\kappa_{\mathrm{FOC}}^{*(0)}\leq\alpha$, the floor
binds, $\kappa^{*(0)}=\alpha$, and labor is determined
from \eqref{eq:foc_b_vit} at $\kappa=\alpha$ (Lemma~\ref{lem:candidate_separable}(ii)).
In this case the interior relation \eqref{eq:mrs_appendix} need not hold.

The threshold $\tilde y^{(0)}(v)$ is not a free boundary. It is the point at which labor in the joint maximizer of \eqref{eq:foc_kappa_vit}-\eqref{eq:foc_b_vit} leaves $\bar b$. When the floor is slack at that transition, it is defined implicitly by 
\begin{equation}\label{eq:tilde_y_def} 
b^{*(0)}_{\mathrm{int}}\bigl(\tilde y^{(0)}(v),v\bigr) = \bar b. 
\end{equation} 
Since $f^{(0)}_{\bar b}=\chi_{\bar b}\,\ddot a_\Lambda$ and $f^{(0)}_{\mathrm{int}}=\chi_{\mathrm{int}}\,\ddot a_\Lambda$, value matching across $\tilde y^{(0)}(v)$ holds only if $\chi_{\bar b}=\chi_{\mathrm{int}}$; with unequal frozen payoffs the regional forms are separate approximations and do not paste continuously (Remark~\ref{rem:piecewise_f}). For the annuitization decision, comparison of $\frac{y^{1-\gamma}}{1-\gamma}f(v)$ with $G(y,v)=\frac{y^{1-\gamma}}{1-\gamma}g(v)$ cancels the common power of $y$, so the comparison reduces to $f(v)$ against $g(v)$. For the obstacle problem \eqref{eq:reduced_ODE}, the exercise set is $\mathcal{S}$ in \eqref{eq:exercise_set}. If the vitality contact set is an interval with a single interior endpoint $v^{*}$, value matching holds at $v^*$, and smooth fit \eqref{eq:smooth_fit} holds there if it is justified. For the frozen-$\chi$ multiplier, Lemma~\ref{lem:no_smooth_fit_frozen} shows that $f^{(0)\prime}_{\mathrm{int}}<g'$ at any crossing, so a crossing $f^{(0)}_{\mathrm{int}}(v)=g(v)$ is not a smooth-fit point. Consistent with Definition~\ref{def:y_star_vitality}, conversion occurs at the purchase threshold $Y_{\mathrm{ill}}(v)$ of \eqref{eq:Y_ill}, whatever the labor regime. This threshold is prescribed and is not a free boundary of the full non-separable problem.
\end{proof}

\subsection{Stochastic-vitality benchmark policies}
\label{appendix:proof_value_function_and_stochastic_policies}
\begin{proof}[Proof of Corollary~\ref{cor:optimal_policies_stochastic}]
For $\sigma_V>0$ the reduced equation is \eqref{eq:HJB_reduced_proof} in
full. Since $f'$ and $f''$ do not enter the first-order conditions, the
maximization over $(p,\kappa,b)$ is identical to the deterministic case:
$p^{*(\sigma_V)}=(\mu-r)/(\gamma\sigma^{2})$ by
\eqref{eq:merton_appendix}, and
\eqref{eq:foc_kappa_det_appendix}-\eqref{eq:b_star_appendix} hold with
$f^{(\sigma_V)}$ in place of $f^{(0)}$, with the same treatment of the floor and the labor bounds. The region ordering carries over,
and after annuitization $b^{*(\sigma_V)}=0$ and
$\kappa^{*(\sigma_V)}=k(v)\,y=y/\ddot a_r(v)$.

Substituting the optimal controls and specializing to the homothetic
benchmark as in \eqref{eq:reduced_ODE_derived} gives
\begin{equation}
-\frac{\sigma_V^{2}}{2}f''(v)+\delta f'(v)+\Lambda f(v)=\chi(v),
\qquad \chi(v)=\gamma f(v)^{1-1/\gamma},
\label{eq:f_ODE_stoch_appendix}
\end{equation}
which is nonlinear in $f$. Freezing $\chi$ at a constant and imposing
$f(0)=0$ with $\lim_{v\to\infty}f(v)=\chi/\Lambda$ selects
\begin{equation}
f^{(\sigma_V)}(v)=\frac{\chi}{\Lambda}\bigl(1-e^{k_1 v}\bigr),
\qquad
k_1=\frac{\delta-\sqrt{\delta^{2}+2\sigma_V^{2}\Lambda}}{\sigma_V^{2}}<0,
\label{eq:f_stoch_solution_appendix}
\end{equation}
as in Proposition~\ref{prop:explicit_f_solution}; by \eqref{eq:annuity_closed_form}, $f^{(\sigma_V)}=\chi\,\ddot a_\Lambda$. Iterating $\chi_{n+1}=\gamma f_n^{1-1/\gamma}$ and re-solving defines a sequence of linear problems; we do not establish convergence of this iteration and use the frozen-$\chi$ solution as the continuation proxy $\widehat H$ (Remark~\ref{rem:chi_determination}).\footnote{Substituting $f^{(\sigma_V)}_{\bar b}$ and $f^{(\sigma_V)}_{\mathrm{int}}$ into \eqref{eq:ansatz_H_proof} gives the regional expressions \eqref{eq:H_stochastic_piecewise}, with $\tilde y^{(\sigma_V)}$ from \eqref{eq:tilde_y_def} when the floor is slack at the transition; with unequal frozen payoffs they do not paste continuously across $\tilde y^{(\sigma_V)}$ (Remark~\ref{rem:piecewise_f}). Comparison with $\frac{y^{1-\gamma}}{1-\gamma}g(v)$ cancels the common power of $y$; for the frozen-$\chi$ multiplier, a crossing with $g$ is not a smooth-fit point (Lemma~\ref{lem:no_smooth_fit_frozen}), while conversion occurs at the prescribed purchase threshold $Y_{\mathrm{ill}}(v)$ of \eqref{eq:Y_ill}, as in the deterministic case (Definition~\ref{def:y_star_vitality}).}
\end{proof}

\begin{remark}[Economic interpretation of Proposition~\ref{prop:lower_bound_annuitization}]
\label{rem:lower_bound_interpretation}
An agent working at the constant level $b_0$ can maintain composite consumption at $m$ until death using labor income alone. Purchasing an annuity requires giving up this labor income and replacing it with annuity payments. Since a fair annuity purchased for $y$ provides $y/\ddot a_r(v)$ per unit of habit, replacing consumption at level $m$ requires wealth of at least $m\,\ddot a_r(v)$. Thus, immediate annuitization cannot be optimal below this wealth level.\footnote{By \eqref{eq:annuity_closed_form}, \(\ddot a_r(v)=(1-e^{-q_rv})/r\), where \(q_r=2r/(\delta+\sqrt{\delta^2+2\sigma_V^2r})\). Since \(q_r\) decreases with \(\sigma_V\) and \(m\) is independent of the vitality parameters, the lower bound \(m\ddot a_r(v)\) increases with \(v\) and decreases with \(\sigma_V\). These monotonicity properties apply to the lower bound alone. Establishing the corresponding properties of the optimal stopping boundary requires additional analysis of the full control and stopping problem.}

\end{remark}

\end{document}